\documentclass[aps,prx,reprint,letterpaper,amsmath,amssymb,longbibliography]{revtex4-2}

\usepackage{graphicx}
\usepackage{bm}
\usepackage[hidelinks]{hyperref}

\newcommand{\Hc}{H_{\mathrm{c}}}
\newcommand{\Hsw}{H_{\mathrm{sw}}}
\newcommand{\Hone}{H_{\mathrm{sw},1}}
\newcommand{\Hv}{H_{5\%}}
\newcommand{\Ms}{M_{\mathrm{s}}}
\newcommand{\Ht}{\mathcal{H}}
\newcommand{\eH}{\bm{e}_H}
\newcommand{\lmin}{\lambda_{\mathrm{min}}}
\newcommand{\dd}{\mathrm{d}}
\newcommand{\ip}[2]{\langle #1,\,#2\rangle}
\newcommand{\Hel}{H_{\mathrm{el}}}

\begin{document}

\title{Differentiable Coercivity}
\author{Yu Miyazaki}
\email{yumiyazaki@preferred.jp}
\affiliation{Preferred Networks, Inc., 1-6-1 Otemachi, Chiyoda-ku, Tokyo 100-0004, Japan}

\begin{abstract}
Coercivity can vary smoothly with a material parameter even as the magnetization response to that parameter at fixed field diverges.
We derive the coercivity gradient in quasistatic micromagnetics.
The magnetization can jump across zero when a metastable minimum merges with a saddle point.
For such jumps, projecting the differentiated equilibrium condition onto the single mode of vanishing stiffness gives the gradient for all cells, provided the same instability sets coercivity.
In a model Nd--Fe--B magnet, two grains that reverse together have coercivity derivatives of opposite sign with respect to their anisotropies.
As the anisotropy of one grain increases, the mode shifts to the other and both derivatives change sign, although the same grains reverse together.
We use the gradient to maximize coercivity at fixed total added anisotropy.
Compared with uniform 2-nm shells inside the grains, the optimized designs raise coercivity, but the first jump can occur at a lower field.
For an isolated skyrmion, symmetry forbids linear coupling of the elongation mode to the field.
We derive the gradient of the elongation field for symmetry-preserving perturbations.
A weak symmetry-breaking in-plane anisotropy $K$ shifts the field in proportion to $|K|^{2/3}$.
\end{abstract}
\maketitle

\section{Introduction}\label{sec:intro}

In traction motors, permanent magnets supply the magnetic flux for torque generation without a rotor excitation current.
The magnets must retain high coercivity at elevated temperatures to withstand opposing fields generated by stator currents~\cite{hono2012,nair2016}.
In Nd--Fe--B magnets, grain-boundary diffusion of dysprosium raises the magnetic anisotropy near grain surfaces and can increase coercivity~\cite{hirota2006,itakura2020}.
The scarcity of dysprosium~\cite{hono2012} makes it important to determine where a fixed amount of added anisotropy produces the largest gain in coercivity.

This practical question is an instance of a general one.
When the magnetization reverses in a jump, coercivity is the threshold of a collective instability, the field at which a metastable state of the magnet ceases to exist.
How such a threshold responds to a change in the parameters of the system has been analyzed for the load at which an elastic structure buckles~\cite{mroz1994,wu1988,ohsaki2005} and for the loading at which a power network loses voltage stability~\cite{greene1997}. Such thresholds have also been moved to prescribed values by optimizing the shape of a flow channel and of a compressed beam~\cite{boulle2022}.

Micromagnetics relates coercivity to grain orientations and the magnetic properties of intergranular layers~\cite{kronmuller1987,kronmuller1988,bance2014,fischbacher2018,bolyachkin2024}.
Simulations of reconstructed microstructures can reproduce measured coercivities~\cite{bolyachkin2024} and resolve the effects of oxide inclusions on local switching fields~\cite{kulesh2026}.
Machine learning can predict local reversal fields~\cite{gusenbauer2020} and guide the optimization of hysteresis curves~\cite{kovacs2024}.
Differentiable micromagnetics gives gradients of stray fields, spin-wave signals, and time-dependent magnetization with respect to material parameters~\cite{abert2017,bruckner2017,papp2021,voronov2025,abert2025,bruckner2023}.
Gradients at a prescribed field or time do not directly give the sensitivity of the coercive field $\Hc$ itself, the field at which the longitudinal magnetization changes sign.

A discontinuous reversal poses a problem for differentiating $\Hc$.
If the longitudinal magnetization crosses zero smoothly, we can calculate the field shift needed to keep it at zero as the anisotropy varies. We obtain this shift from the slope of the magnetization curve and the response to anisotropy at fixed field, both evaluated at the crossing.
In a quasistatic sweep, however, the magnetization can jump from positive to negative. There is then no zero to track, and both derivatives can diverge as the field approaches the jump from below.

Here we propose a method for computing the gradient of $\Hc$ with respect to local material parameters.
The key observation is that the field $\Hc$ at which the magnetic response becomes singular can vary smoothly with anisotropy.
We follow the instability at which the longitudinal magnetization first changes sign, even when other jumps precede it.
The pattern of spin rotation at this instability determines how a local material change shifts $\Hc$.

\begin{figure*}[!tp]
\centering
\includegraphics[width=\textwidth]{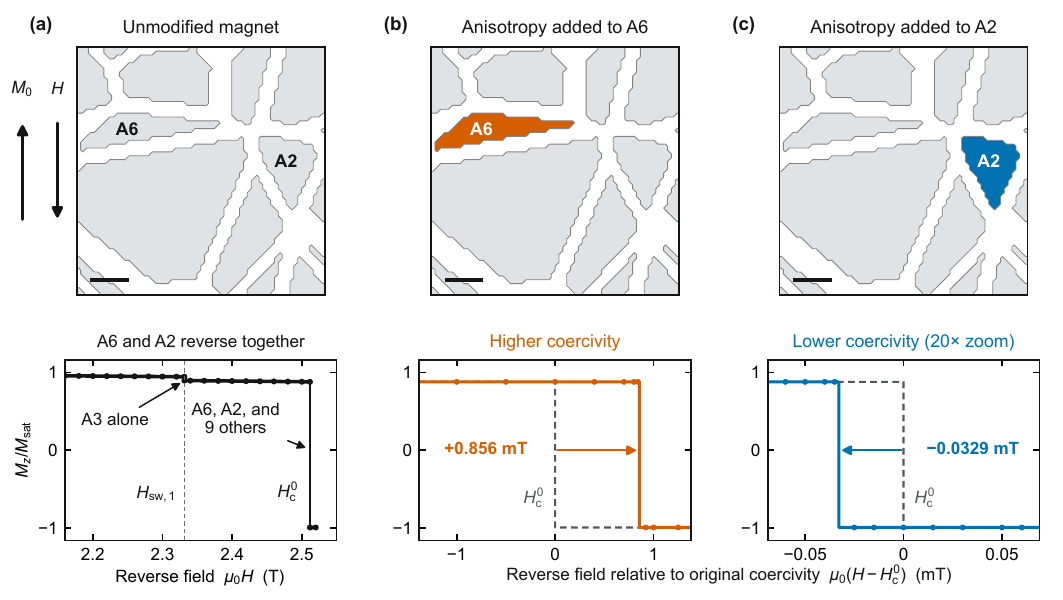}
\caption{\label{fig:events}Opposite shifts of the coercive field in sample~A for equal additions of anisotropy.
(a) Section through the unmodified magnet (gray grain interiors and white intergranular regions) and demagnetization curve for a field $H$ opposing the initial magnetization $M_0$. Grain A3 reverses at $\Hone$ and the other eleven at the original coercive field $H_{\rm c}^0$. The sample magnetization $M_z$ is normalized by its saturation value $M_{\rm sat}$.
(b),(c) The anisotropy constant $K_1$ is increased uniformly in A6 (orange) or A2 (blue). In each case the increase times the grain interior volume is $2.60\times10^{-20}$~J, equivalent to a 0.1\% increase in $K_1$ in A6. Dots show computed states and dashed curves the unmodified magnet. The field axis in (c) is expanded by a factor of 20 relative to (b).
All sections are at $x=24.5$~nm and exclude A3. Scale bars, 10~nm.}
\end{figure*}

Knowing which grains reverse at $\Hc$ does not tell us where added anisotropy raises $\Hc$.
Figure~\ref{fig:events} shows an example from our simulations of a twelve-grain magnet (sample~A, grains A0 through A11).
As we increase the field opposing the initial magnetization, A3 reverses at the first jump [Fig.~\ref{fig:events}(a)]. The other eleven grains reverse together at $\Hc$.
Adding anisotropy to A6 raises $\Hc$ [Fig.~\ref{fig:events}(b)], whereas adding the same amount to A2 lowers it [Fig.~\ref{fig:events}(c)].
As we further increase the anisotropy of A6, the unstable rotation shifts from A6 to A2. Both derivatives change sign while the same eleven grains still reverse together.

We therefore update the gradient as we redistribute a fixed amount of anisotropy.
Optimizing the distribution raises $\Hc$ relative to a uniform addition in 2-nm shells inside the grains. Reversal can nevertheless begin at a lower field than in the shell design.
In one magnet, the grain that receives the most anisotropy per unit volume when we delay the first jump receives none when we maximize coercivity.

Tracking the loss of stability also reveals how symmetry controls the response of a switching field.
In an isolated skyrmion, symmetry forbids linear coupling between the field and the mode that elongates the skyrmion. For perturbations that preserve this symmetry, we derive the gradient of the elongation field.
A weak symmetry-breaking in-plane anisotropy $K$ shifts it in proportion to $|K|^{2/3}$.

\section{Differentiating a switching field}\label{sec:fold}
\subsection{Model magnets and reversal protocol}

A periodic 64-nm cube containing twelve Nd--Fe--B grains represents the interior of a magnet in a closed magnetic circuit.
The mean grain volume before introducing the boundary layers corresponds to a sphere 35~nm in diameter.
Ferromagnetic layers 4~nm thick separate the grains. We distinguish the intergranular phase (IGP) between pairs of grains from the more weakly magnetized triple junctions (TJ) where three or more grains meet.
We use 1-nm cubic cells and material parameters motivated by hot-deformed magnets~\cite{bolyachkin2024} (Appendix~\ref{app:model}).

Starting from saturation along $+z$, we increase a reverse field of magnitude $H$ along $\eH=-\hat{\bm z}$. Fields are quoted as $\mu_0H$ in tesla.
Between instabilities the magnet follows a continuous sequence of local energy minima, called a metastable branch. At each instability it relaxes to another minimum.
We write $\Hsw$ for the field of the jump under study.

We identify the coercive field from the net longitudinal magnetization $M_z$.
At the $k$th jump in the sweep, the field is $H_k$ and $M_z$ jumps from $M_z^{k,-}$ to $M_z^{k,+}$.
If $M_z$ changes sign for the first time at this jump, then
\begin{equation}
  \Hc=H_k,\qquad M_z^{k,-}>0>M_z^{k,+}.
  \label{eq:selection}
\end{equation}

We denote by $\Hone$ the field of the first jump, defined as the earliest irreversible change above the detection threshold (Appendix~\ref{app:search}).
A grain counts as reversed when its mean interior magnetization along $z$ becomes negative.

\begin{figure*}[!tp]
\centering
\includegraphics[width=\textwidth]{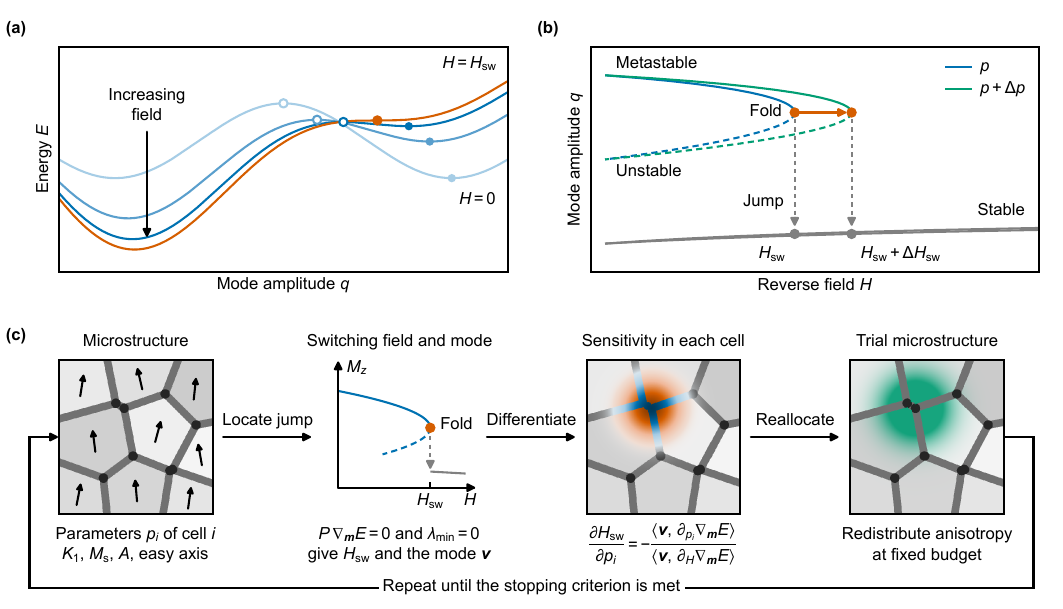}
\caption{\label{fig:concept}Schematic illustration of the switching field and its derivative at a fold.
(a) Energy $E$ versus the amplitude $q$ of the critical mode as the reverse field $H$ increases. The metastable minimum (filled circles) and saddle point (open circles) merge at $\Hsw$.
(b) Equilibrium branches for two values of the material parameter $p$. The horizontal arrow marks the shift of the turning point (fold) where the metastable (solid) and unstable (dashed) branches meet. Vertical arrows indicate jumps.
(c) Optimization at fixed total added anisotropy. Arrows in the grains indicate easy axes. The critical mode $\bm v$ determines the local sensitivities [Eq.~\eqref{eq:fold}], shown in orange (positive) and blue (negative). Green marks the updated allocation. The operator $P$ projects onto the local tangent planes.}
\end{figure*}

The two samples used to illustrate the method differ in grain geometry and easy-axis orientations.
In sample~A, the first jump ($k=1$) reverses only A3, so $\Hone=H_1$ and $\Hc=H_2$. This allows us to compare the sensitivities of successive jumps.
In sample~B (grains B0 through B11), the unmodified magnet reverses in a single jump, $\Hone=H_1=\Hc$. We use this sample to study how a redistribution of anisotropy separates these fields.

Suppose a small material change preserves the sequence of branches and the instability in Eq.~\eqref{eq:selection}.
Earlier jumps may shift in field, but each still leads to the same metastable branch.
The derivative of $H_k$ can then be obtained on the selected branch without differentiating through the earlier jumps.

\subsection{Divergent response and smooth motion of the jump}\label{sec:motion}

Let $p$ be a material parameter.
If $M_z$ crosses zero smoothly, differentiating $M_z(\Hc(p),p)=0$ gives
\begin{equation*}
 \frac{\dd\Hc}{\dd p}
 =-\left.\frac{\partial_p M_z}{\partial_H M_z}\right|_{H=\Hc},
 \qquad \partial_H M_z\ne0 .
\end{equation*}
At the jump in Eq.~\eqref{eq:selection}, the quasistatic path skips $M_z=0$, so there is no root at which to evaluate this ratio.

Directly differentiating a numerical field sweep introduces a second difficulty.
On a uniform grid $H=n\Delta H$, the first sampled field at or above the jump is $\widehat H_{\rm c}(p)=\Delta H\lceil\Hc(p)/\Delta H\rceil$.
This estimate converges to $\Hc$ as $\Delta H\to0$, yet its derivative with respect to $p$ is zero while the jump stays between the same two grid points.

We follow the endpoint of the metastable branch as $p$ varies.
Here the metastable minimum merges with a saddle point at $\Hsw$, where the energy barrier to reversal vanishes [Fig.~\ref{fig:concept}(a)].
The equilibrium curve turns back toward lower fields [Fig.~\ref{fig:concept}(b)].
This turning point is called a \emph{fold}, or saddle-node bifurcation.

At a simple fold, the energy curvature (stiffness) vanishes for just one spin rotation pattern, the \emph{critical mode}.
To isolate its contribution to the response of $M_z$, we fix the amplitude $q$ of this mode and relax all other degrees of freedom.
If the minimum lies at $q(H,p)$, the magnetization along the branch is $M_z(H,p)=\mathcal M(q(H,p),H,p)$, where $\mathcal M$ is a smooth function of its arguments.

Let $E(q,H,p)$ be the energy after this relaxation and $\phi=\partial_q E$ its slope along the mode.
Subscripts denote partial derivatives.
At a metastable minimum $\phi=0$ and the stiffness $\phi_q$ is positive.
For $\zeta=p$ or $H$, implicit differentiation gives $\partial_\zeta q=-\phi_\zeta/\phi_q$, so the chain rule yields
\begin{equation*}
 \partial_\zeta M_z
 =\mathcal M_\zeta+\mathcal M_q\,\partial_\zeta q
 =\mathcal M_\zeta-\mathcal M_q\frac{\phi_\zeta}{\phi_q}.
\end{equation*}
Here $\mathcal M_\zeta$ is the response at fixed $q$, and $\mathcal M_q\,\partial_\zeta q$ is the contribution from the displacement of the minimum.

At the switching field $\Hsw$ the minimum meets the top of the barrier at $q=q_{\rm c}$, where $\phi=\phi_q=0$. Because $\phi_q=0$ there, the equilibrium condition $\phi=0$ reads $\phi_H{(H-\Hsw)}+\tfrac12\phi_{qq}{(q-q_{\rm c})^2}=0$ to leading order.
At a simple fold $\phi_H \phi_{qq}\ne0$, so the equilibrium curve turns quadratically, $\Hsw-H\propto(q-q_{\rm c})^2$.
The stiffness $\phi_q$ vanishes linearly in $q-q_{\rm c}$. If $\mathcal M_q \phi_\zeta\ne0$ there, the displacement term in $\partial_\zeta M_z$ diverges as $(\Hsw-H)^{-1/2}$. The difficulty in obtaining the coercivity derivative from responses at fixed field lies in this divergence, which enters both derivatives in the ratio for a smooth crossing.

To follow the fold as $p$ varies, we solve $\phi=\phi_q=0$ for $q_{\rm c}$ and $\Hsw$ [Fig.~\ref{fig:concept}(b)].
At the fold the matrix of partial derivatives of $(\phi,\phi_q)$ with respect to $(q,H)$ has determinant $-\phi_H \phi_{qq}\ne0$, so both unknowns vary smoothly with $p$.
Differentiating $\phi(q_{\rm c}(p),\Hsw(p),p)=0$ along this family gives
\begin{equation*}
 \phi_q\frac{\dd q_{\rm c}}{\dd p}
  +\phi_H\frac{\dd\Hsw}{\dd p}+\phi_p=0 .
\end{equation*}
The vanishing stiffness $\phi_q$ multiplies the finite derivative $\dd q_{\rm c}/\dd p$, so the first term drops out.

The same derivative can be recovered from below the jump. If $\mathcal M_q\ne0$ at the fold, the common factor $-\mathcal M_q/\phi_q$ cancels in the limiting ratio of the two responses, giving
\begin{equation}
 \frac{\dd\Hsw}{\dd p}
 =-\left.\frac{\phi_p}{\phi_H}\right|_{\rm fold}
 =-\lim_{H\uparrow\Hsw}\frac{(\partial_p M_z)_H}{(\partial_H M_z)_p} .
 \label{eq:scalar}
\end{equation}
For the coercive jump, this limit is taken as $M_z$ approaches the positive value $M_z^{k,-}$ just before reversal.

\subsection{From the critical mode to the gradient}\label{sec:gradient}

We now express the derivative in terms of the magnetization in every cell of the micromagnetic model.
Cell $i$ has volume $V_i$ and magnetization $M_{{\rm s},i}\bm m_i$.
The unit vector $\bm m_i$ has longitudinal component $m_{z,i}$.
For the polycrystals the energy is the discretization of
\begin{equation}
\begin{aligned}
 E=\int\!\dd V\,\big[ & A|\nabla\bm m|^2
  +K_1\big(1-(\bm m\!\cdot\!\bm u)^2\big)\\
 &-\tfrac12\mu_0\Ms\,\bm m\!\cdot\!\bm H_{\rm d}
  -\mu_0\Ms H\,\bm m\!\cdot\!\eH\big].
\end{aligned}
\label{eq:energy}
\end{equation}
Here $A$ is the exchange stiffness, $K_1$ the uniaxial anisotropy constant, $\bm u$ the easy axis, $\Ms$ the saturation magnetization, and $\bm H_{\rm d}$ the demagnetizing field.
Each material parameter can vary from cell to cell.

Because $|\bm m_i|=1$, a small rotation changes $\bm m_i$ in the plane perpendicular to it.
The projection $P$ onto these tangent planes has diagonal blocks $I-\bm m_i\bm m_i^{\mathsf T}$, with $I$ the identity matrix.
The equilibrium condition and the matrix of energy curvatures for these rotations (the Hessian) are
\begin{align}
 \bm g&=P\nabla_{\bm m}E=0,\label{eq:equilibrium}\\
 \Ht&=P(\nabla^2_{\bm m}E-\Lambda)P,\label{eq:hessian}
\end{align}
where $\Lambda$ has blocks $(\bm m_i\cdot\nabla_{\bm m_i}E)I$.
The term $-\Lambda$ accounts for the curvature of the unit spheres.

We set aside rotations that cost no energy because of an exact symmetry. At a simple fold just one remaining rotation pattern $\bm v$ has zero stiffness, $\Ht\bm v=0$.
The coordinate $q$ of Sec.~\ref{sec:motion} corresponds locally to the amplitude of this mode, with $\delta\bm m_i=\bm v_i\,\delta q$ to first order.

At fixed field, the response to a material change obeys $\Ht(\partial_p\bm m)_H=-\partial_p\bm g$.
Let $\ip{\bm a}{\bm b}$ denote the sum over cells of $\bm a_i\cdot\bm b_i$.
Taking the inner product with $\bm v$ gives zero on the left by symmetry of $\Ht$. The fixed-field equation therefore has no solution if $\ip{\bm v}{\partial_p\bm g}\ne0$.

Following the fold allows a shift of the field to balance the force exerted by the material change along $\bm v$.
This balance requires that the field couple to the mode, $\ip{\bm v}{\partial_H\bm g}\ne0$.
If the stiffness also changes to first order along $\bm v$, the fold state $\bm m_{\rm c}(p)$ and field $\Hsw(p)$ vary smoothly with $p$~\cite{seydel2010,moore1980}.
Differentiating Eq.~\eqref{eq:equilibrium} along this family and projecting onto the tangent planes gives
\begin{equation}
 \Ht\frac{\dd\bm m_{\rm c}}{\dd p}
 +\partial_H\bm g\,\frac{\dd\Hsw}{\dd p}
 +\partial_p\bm g=0 .
\end{equation}
Taking the inner product with $\bm v$ eliminates the first term by symmetry of $\Ht$.
Since $\bm v$ is tangent, it also removes $P$ from the remaining terms. Thus
\begin{equation}
 \frac{\dd\Hsw}{\dd p}
 =-\frac
   {\ip{\bm v}{\partial_p\nabla_{\bm m}E}}
   {\ip{\bm v}{\partial_H\nabla_{\bm m}E}} .
 \label{eq:fold}
\end{equation}
For the jump selected by Eq.~\eqref{eq:selection}, Eq.~\eqref{eq:fold} gives the coercivity derivative $\dd\Hc/\dd p$ directly, even after earlier jumps.
A related result gives the change in the load at which an elastic structure loses stability [Eq.~(28) of Ref.~\cite{mroz1994} and Refs.~\cite{wu1988,ohsaki2005}].

In a magnet, the numerator measures how a material change affects the energy slope along the critical mode.
The denominator is $-\mu_0\sum_i M_{{\rm s},i}V_i\,\bm v_i\cdot\eH$.
It is proportional to the change in $M_z$ per unit mode amplitude, the factor $\mathcal M_q$ in the one-coordinate model.
The arbitrary sign and normalization of $\bm v$ cancel.

All components of the gradient share the same denominator. To evaluate the numerators, we collect the cell parameters in $p$ and form the scalar
\begin{equation}
 L(p)=\ip{\bm v}{\nabla_{\bm m}E(\bm m_{\rm c},\Hsw,p)} .
\end{equation}
When varying $p$ we hold $\bm m_{\rm c}$, $\bm v$, and $\Hsw$ fixed.
Although $L$ vanishes at equilibrium, its partial derivatives at this fixed state are generally finite and nonzero.
We evaluate $L$ from the effective field, including the factors $M_{{\rm s},i}V_i$ that convert field to energy gradient.
Applying the chain rule backward from this scalar to all input parameters gives $\nabla_p L$ in one pass. This procedure is called reverse-mode automatic differentiation.
Once the critical state and mode are known, computing the gradient requires no further solution of the equilibrium equations.

\subsection{Locating the critical state and mode}

Evaluating Eq.~\eqref{eq:fold} requires both the magnetic state and the critical mode at the jump selected by the field sweep.
We follow the metastable branch in field~\cite{newell2000,insinga2020}, first sweeping from saturation to bracket the jump, then bisecting the interval from the metastable side.

We measure mode stiffness in tesla by solving $\Ht\bm v=\lambda M\bm v$. The matrix $M$ weights each cell by its saturation moment, $M_{ii}=M_{{\rm s},i}V_i I$.
The smallest eigenvalue $\lmin$ gives the lowest stiffness. Near a simple fold it obeys $\lmin^2\propto\Hsw-H$.
This relation gives an estimate of the switching field. Starting at the closest metastable state, we solve for equilibrium and zero stiffness together by Newton iteration (Appendix~\ref{app:search}).
An additional eigenvalue calculation tests for unstable modes outside the direction followed in the search.
Repeating this search after each change in anisotropy allows the instability to move between grains during optimization [Fig.~\ref{fig:concept}(c)].

\section{Numerical evaluation of the coercivity derivative}\label{sec:tests}

\subsection{Slow convergence of estimates below the jump}

Equation~\eqref{eq:scalar} suggests a shortcut. We could evaluate the ratio of magnetization responses at the last stable state of a field sweep and avoid solving for the instability itself.
We test this approximation in sample~B, where $\mu_0\Hone=\mu_0\Hc=2.2927$~T.

\begin{figure}[!tb]
\centering
\includegraphics[width=85mm]{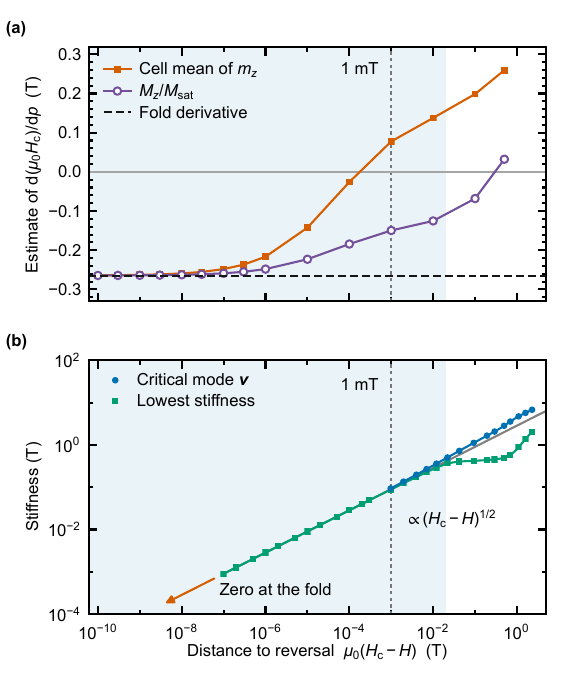}
\caption{\label{fig:approach}Estimates of the coercivity derivative and mode stiffness in sample~B as the field approaches reversal (right to left). In both panels the shading marks the last 20~mT and the dotted line marks 1~mT below reversal.
(a) Estimates from Eq.~\eqref{eq:proxy} for a fractional change $p$ in the saturation magnetization between grains, excluding triple junctions, at fixed $A/\Ms^2$. Calculations for the cell mean (squares) and normalized moment (circles) extend to $10^{-10}$~T below reversal. The dashed line gives the derivative at the fold.
(b) Stiffness along the critical mode (blue circles) and lowest stiffness (green squares). Within about 1~mT of reversal we compute only the lowest stiffness, down to a distance of $10^{-7}$~T. The gray line is a square-root fit.}
\end{figure}

Varying the saturation magnetization of the IGP separates two contributions to the magnetic response.
We change $\Ms$ there by a fraction $p$ at fixed $A/\Ms^2$, leaving the grains and triple junctions unchanged.
The unweighted mean of $m_{z,i}$ responds only to changes in spin direction. In $M_z/M_{\rm sat}$ the weights $M_{{\rm s},i}V_i$ also change directly with $p$.

For either average $Y$ and $h=\mu_0H$, the ratio of branch responses is
\begin{equation}
 D_Y(h)=-\frac{\partial Y/\partial p}{\partial Y/\partial h}.
 \label{eq:proxy}
\end{equation}
This is the change in field that keeps $Y$ fixed per unit change in $p$.
If $Y$ changes to first order along the critical mode, the diverging response of this mode enters both derivatives.
Then $D_Y(h)$ approaches $\dd(\mu_0\Hc)/\dd p$ with a correction generically proportional to $(\mu_0\Hc-h)^{1/2}$ (Supplemental Note~1~\cite{supplemental}).

At 1~mT below the jump, just $1/200$ of the initial 0.2-T field step, the two estimates differ even in sign [Fig.~\ref{fig:approach}(a)]. The cell mean gives $+0.0777$~T and the normalized moment gives $-0.1496$~T.
Each calculation has converged to the shift of a fixed magnetization level, which differs substantially from the shift of the jump.

At the jump itself, Eq.~\eqref{eq:fold} gives
\begin{equation}
  \left.\frac{\dd(\mu_0\Hc)}{\dd\ln M_{\rm s}^{\rm IGP}}\right|_{A\propto\Ms^2}
  =-0.2646~{\rm T},
  \label{eq:sign}
\end{equation}
in agreement with independent field sweeps to a relative deviation of $1.5\times10^{-8}$.
At 0.1~mT below the jump, a distance comparable to the width of the bisection bracket, both estimates have the correct sign but their relative errors are still 90\% and 30\%, respectively.
The first sampled points with errors below 1\% lie only $10^{-9}$ and $10^{-8}$~T below the jump, respectively. Sampling this close already requires an accurate estimate of the jump field.

The slow approach to the coercivity derivative reflects the contribution of other modes to both derivatives in Eq.~\eqref{eq:proxy}.
Figure~\ref{fig:approach}(b) compares the lowest stiffness with the stiffness along the mode that initiates reversal~\cite{newell2000}, projected onto the local tangent planes at each field.
Over most of the sweep, spins between grains rotate more easily. Only in the last 20~mT does the mode of lowest stiffness approach the critical mode.
Even then, the finite contributions from other modes can be large compared with the singular contribution.

\subsection{Accuracy and computational cost}\label{sec:accuracy}

We test Eq.~\eqref{eq:fold} against independent field sweeps in sample~B for 11 perturbations ranging from a change in a whole phase to a rotation of one grain's easy axis.
We repeat each sweep for positive and negative perturbations of two sizes and extrapolate central differences to zero step.
When the same instability sets coercivity, the relative deviations from these independent estimates range from $10^{-11}$ to $2\times10^{-6}$ (Appendix~\ref{app:fd} and Supplemental Table~S1).
Larger perturbations can change which instability sets coercivity (Secs.~\ref{sec:competition} and \ref{sec:kinks}).
Appendix~\ref{app:bench} gives analytic tests for coherent rotation and domain-wall depinning.
The computed gradient also satisfies, to four digits, an exact sum rule that follows from the scaling of the energy (Supplemental Note~2).

The separate derivatives of $\mu_0\Hc$ with respect to $\ln\Ms$ and $\ln A$ in the IGP are $-1.3280$ and $+0.5317$~T, respectively (Supplemental Table~S1).
With $A\propto\Ms^2$, the second contribution enters twice, giving $-0.2646$~T as in Eq.~\eqref{eq:sign}.
Supplemental Fig.~S1 maps the local derivatives for $\Ms$, exchange stiffness, and easy-axis orientation.

Locating the instability accounts for nearly all the computational cost (Appendix~\ref{app:fd}).
In the largest calculation, with 1820 grains and $256^3$ cells, finding the critical state and mode takes 31~min on one H200 GPU. Evaluating the full gradient then takes an additional 18~ms.

\section{Local sensitivity of coercivity}\label{sec:which}

The sensitivity can remain localized even when reversal extends over many grains. In a magnet with 1820 grains, the most sensitive 1\% of grain cells account for 97\% of the positive sensitivity to $K_1$ at coercivity (Supplemental Fig.~S2 and Movie~1).

\subsection{The sign of a local response}

\begin{figure*}[!tp]
\centering
\includegraphics[width=\textwidth]{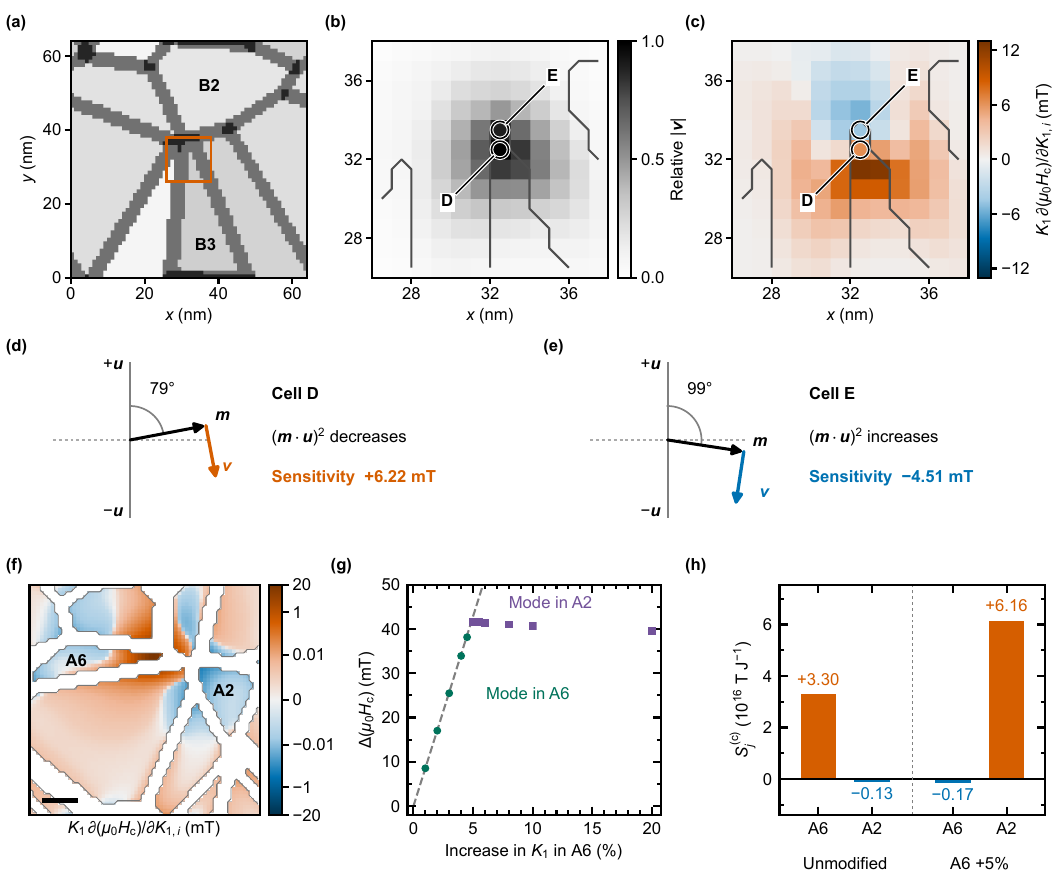}
\caption{\label{fig:maps}Critical modes and signed sensitivities of coercivity to anisotropy.
(a) Sample~B at $z=8.5$~nm, with grains, the intergranular phase, and triple junctions in order of increasing darkness.
(b),(c) Normalized mode amplitude and local derivative scaled by $K_1$ in the boxed region. Circles mark neighboring cells D and E of B3.
(d),(e) Magnetization $\bm m$ and the projection of the mode $\bm v$ onto the plane spanned by $\bm m$ and the easy axis $\bm u$ in cells D and E. Sensitivities are those in (c).
(f) Local sensitivity in the section of sample~A shown in Fig.~\ref{fig:events} (scale bar, 10~nm). Values range from $-0.13$ to $+19$~mT. The scale is logarithmic outside $\pm0.001$~mT and linear within.
(g) Coercivity shift with increasing $K_1$ in A6 (dashed line, initial slope). A6 (circles) or A2 (squares) carries the largest share of the squared mode amplitude.
(h) Sensitivities per joule [Eq.~\eqref{eq:grain}] before and after a 5\% increase in $K_1$ in A6.}
\end{figure*}

The sign of the local anisotropy derivative depends on the direction of spin rotation in the critical mode.
For a change in the anisotropy constant of cell $i$, Eq.~\eqref{eq:fold} gives
\begin{equation}
 \frac{\partial(\mu_0\Hc)}{\partial K_{1,i}}=
 -\frac{2V_i(\bm m_i\!\cdot\!\bm u_i)(\bm v_i\!\cdot\!\bm u_i)}
 {\sum_j M_{{\rm s},j}V_j\,\bm v_j\!\cdot\!\eH} .
 \label{eq:localK}
\end{equation}
We choose the sign of $\bm v$ so that its moment along the reverse field is positive.
Where a displacement along $\bm v$ increases $(\bm m_i\cdot\bm u_i)^2$, increasing $K_{1,i}$ favors that displacement and lowers the switching field.
Where the displacement reduces the alignment, the same change raises the field.

In sample~B the critical mode peaks at the tip of B3 [Figs.~\ref{fig:maps}(a) and \ref{fig:maps}(b)]. Two cells there, D and E, have derivatives of opposite sign despite being only 1~nm apart [Fig.~\ref{fig:maps}(c)].
In both cells the mode rotates the magnetization away from $+\bm u$.
In cell D the magnetization makes an angle of $79^\circ$ with $+\bm u$. The rotation takes it closer to the plane perpendicular to the easy axis, so increasing $K_1$ raises $\Hc$.
In cell E the angle is already $99^\circ$. The same sense of rotation brings the magnetization closer to $-\bm u$, so increasing $K_1$ lowers $\Hc$ [Figs.~\ref{fig:maps}(d) and \ref{fig:maps}(e)].
Subdividing each cell into eight preserves the sign in every subcell of cells D and E.

A negative response can also extend over a whole grain.
In B2, every interior cell has $\bm m_i\cdot\bm u_i>0.80$ when $\bm u_i$ is oriented toward positive $z$. In 86\% of these cells the critical mode initially rotates the spin \emph{toward} $+\bm u_i$.
In the sum over B2, these rotations toward the easy axis outweigh those away from it. Thus a larger $K_1$ favors the initial motion even though B2 ultimately reverses. The negative sign persists for $1$, $1/2$, and $1/3$~nm cells.

\subsection{Grains reversing in the same jump}\label{sec:ranking}

To compare grains of different sizes in Fig.~\ref{fig:events}, we add the same amount of anisotropy to one grain at a time.
For a grain $j$ of interior volume $V_j^{\rm g}$, a uniform increase $\delta K_{1,j}$ adds $\delta\mathcal K=V_j^{\rm g}\delta K_{1,j}$ joules.
We write $h_1=\mu_0\Hone$ and $h_{\rm c}=\mu_0\Hc$. For $X=1$ or $\mathrm{c}$, the sensitivity per joule is
\begin{equation}
 S_j^{(X)}=\frac{1}{V_j^{\rm g}}\sum_{i\in j}
 \frac{\partial h_X}{\partial K_{1,i}} .
 \label{eq:grain}
\end{equation}
Only grain interiors enter the sum. To first order, $\delta h_X=S_j^{(X)}\delta\mathcal K$.
At fixed $\delta\mathcal K$, a larger grain receives a smaller increase in $K_1$.

In sample~A, grain A3 reverses at $\mu_0\Hone=2.331$~T and the other eleven at $\mu_0\Hc=2.512$~T.
The critical mode peaks in A3 at the first jump and in A6 at coercivity (Supplemental Fig.~S3). Among the eleven grains that reverse together, $S_j^{(\rm c)}$ is largest in A6 and negative in A2 and A8.
The response in A7, the next most sensitive grain, is 6.9\% of that in A6.

As the spins rotate along the critical mode, the net magnetic moment along $z$ decreases. The mean $m_z$ decreases in A6 but increases in A2.
Just before the jump, the spin at the mode maximum in each grain is already tilted from its easy axis by $87^\circ$ in A6 and $79^\circ$ in A2.
In A6 the largest rotations increase this tilt. Their positive contributions to Eq.~\eqref{eq:grain} dominate even though more than half the cells contribute negatively [Fig.~\ref{fig:maps}(f)].
In A2 the largest rotations bring the spins back toward the easy axis. Increasing $K_1$ in A2 therefore favors the initial motion and lowers $\Hc$, even though A2 subsequently reverses with A6.

At the mode maximum in A2, all three neighboring spins in the boundary layer also turn toward $+z$.
To identify what drives this rotation, we displace the surrounding spins along the critical mode and calculate the response of A2 to the resulting exchange and demagnetizing fields separately (Supplemental Note~3).
On the 1-nm grid, exchange across the boundary of A2 accounts for 81\% of the negative derivative and the demagnetizing field of the surrounding spins for the remaining 19\%.

We verify the shifts by repeating the sweep from saturation for additions of $\delta\mathcal K=1.30\times10^{-20}$ and $2.60\times10^{-20}$~J to individual grains.
The larger addition shifts $\mu_0\Hc$ by $+0.856$~mT in A6 and $-0.0329$~mT in A2, compared with first-order predictions of $+0.857$ and $-0.0331$~mT (Supplemental Fig.~S3).

Opposite signs among grains that reverse together are not peculiar to sample~A.
Among the grains reversing at coercivity, we find both signs in the unmodified samples~A and~B and in all four 96-grain cases, which cover two strengths of intergranular coupling (Appendix~\ref{app:model} and Supplemental Table~S2).

\subsection{The first jump and the coercive jump}

The grain most effective at delaying the first jump can have little effect on coercivity.
Let $j_1$ and $j_{\rm c}$ maximize the sensitivities of the first jump and of coercivity, respectively.
The signed ratio
\begin{equation}
 R=\frac{S_{j_1}^{({\rm c})}}{S_{j_{\rm c}}^{({\rm c})}}
 \label{eq:ratio}
\end{equation}
measures how much of the best possible first-order gain in coercivity we obtain by choosing $j_1$.
In sample~A, $j_1$ is A3 and $j_{\rm c}$ is A6. The same infinitesimal addition to A3 gives only 0.87\% of the coercivity shift obtained in A6.

Where a single jump reverses the sample, as in sample~B, the two gradients coincide.
Sample~A reverses in stages, as do all four 96-grain cases. Two of the latter share a geometry and differ in intergranular coupling.
In every case of reversal in stages that we examined, $j_1$ has already reversed just before the coercive jump, while $j_{\rm c}$ has yet to reverse. The root-mean-square amplitude of the critical mode in $j_1$ is less than 1\% of that in $j_{\rm c}$.
The magnitude of $R$ stays below 1\%, and $R$ can be negative (Supplemental Table~S2).

\subsection{A change in the critical mode}\label{sec:competition}

Two sites can compete to initiate reversal from the same metastable branch. If either instability would reverse the net moment, the lower of their two fields sets $\Hc$.
Where the fields cross with different slopes, $\Hc$ has a kink. A bicrystal illustrates this mechanism (Supplemental Note~4).

In sample~A, increasing $K_1$ in A6 changes which grain controls the jump [Fig.~\ref{fig:maps}(g)].
Increasing $K_1$ in A6 alone by 1\% raises $\mu_0\Hc$ by 8.54~mT, close to the predicted 8.57~mT.
At a 4.5\% increase the critical mode is still concentrated in A6. At 5\% it is concentrated in A2, although the same eleven grains reverse together.
This abrupt change is consistent with competition between the two sites. The sampled fields do not resolve an exact crossing.

Both grain sensitivities change sign [Fig.~\ref{fig:maps}(h)]. A further increase in A6 now lowers $\Hc$, while A2 gives the largest gain per joule. For a further addition of $\delta\mathcal K=2.60\times10^{-21}$~J, the gradient recomputed at 5\% predicts shifts in $\mu_0\Hc$ of $+0.1599$~mT for A2 and $-0.00446$~mT for A6, and independent sweeps from saturation give $+0.1602$ and $-0.00438$~mT.
The gain therefore falls from 41.6~mT at a 5\% increase to 39.6~mT at 20\%.
Halving the cell size reduces the gain at 20\% to 23.6~mT, but the mode has shifted to A2 by 5\% on both grids.

Adding anisotropy to A3 can instead merge the two jumps. When A3 receives the amount that would raise $K_1$ in A6 by 10\%, all twelve grains reverse together.
The critical mode remains concentrated in A6, but $\mu_0\Hc$ falls by 73.7~mT.

We therefore identify the jump that sets $\Hc$ and its critical mode after every design step.

\section{Redistributing anisotropy at fixed budget}\label{sec:design}

\subsection{Three design targets}

Permanent magnet grades specify a minimum intrinsic coercivity $\Hc$~\cite{iec2023}.
In a traction motor, even partial demagnetization can reduce torque~\cite{nair2016}.
We therefore compare $\Hc$ with two measures of partial reversal, the first jump field $\Hone$ and the field $\Hv$ at which the reversed grains first occupy more than 5\% of the total grain-interior volume.
We use 5\% as an illustrative tolerance. In sample~B the reversed fraction is 2.7\% for B3 alone and 7.6\% once B4 has also reversed.

We maximize each field separately, distributing the same amount of anisotropy among the $181\,377$ grain-interior cells of sample~B.
The increment $\Delta K_{1,i}$ in each cell is bounded between zero and 50\% of $K_1$.
The budget $\sum_i V_i\Delta K_{1,i}$ is 5\% of $K_1$ times the total grain-interior volume.

The four reference designs in Table~\ref{tab:fields} distribute the increment uniformly throughout the grains, uniformly in shells 1 or 2~nm thick inside the grains, or by filling cells in order of decreasing initial coercivity derivative.
The shells model the preferential enrichment of grain surfaces by dysprosium diffusion~\cite{itakura2020}. We vary only $K_1$ to isolate the effect of placement.

Each optimization starts from the 2-nm shell. At every trial we locate the jump that sets the chosen field and recompute its critical mode and gradient [Fig.~\ref{fig:concept}(c)]. We combine gradients from several trials to account for changes in the instability (Appendix~\ref{app:design}).

\begin{table}[!htbp]
\caption{\label{tab:fields}Reverse fields $\mu_0 H$ (T) in sample~B at the first jump ($\Hone$), reversal of more than 5\% of the grain-interior volume ($\Hv$), and coercivity ($\Hc$). All modified magnets have the same total added anisotropy. Boldface indicates column maxima.}
\begin{ruledtabular}
\begin{tabular}{lccc}
Anisotropy placement & $\Hone$ & $\Hv$ & $\Hc$\\
\hline
No increment & 2.293 & 2.293 & 2.293\\
Uniform in grains & 2.350 & 2.354 & 2.392\\
Uniform 2-nm shell & 2.449 & 2.466 & 2.522\\
Uniform 1-nm shell & 2.547 & 2.547 & 2.547\\
Initial ranking & 2.605 & 2.605 & 2.605\\
\hline
Optimized for $\Hone$ & \textbf{2.841} & 2.841 & 2.841\\
Optimized for $\Hv$ & 2.324 & \textbf{2.991} & 2.991\\
Optimized for $\Hc$ & 2.330 & 2.347 & \textbf{3.222}\\
\end{tabular}
\end{ruledtabular}
\end{table}

\begin{figure*}[!tp]
\centering
\includegraphics[width=.98\textwidth]{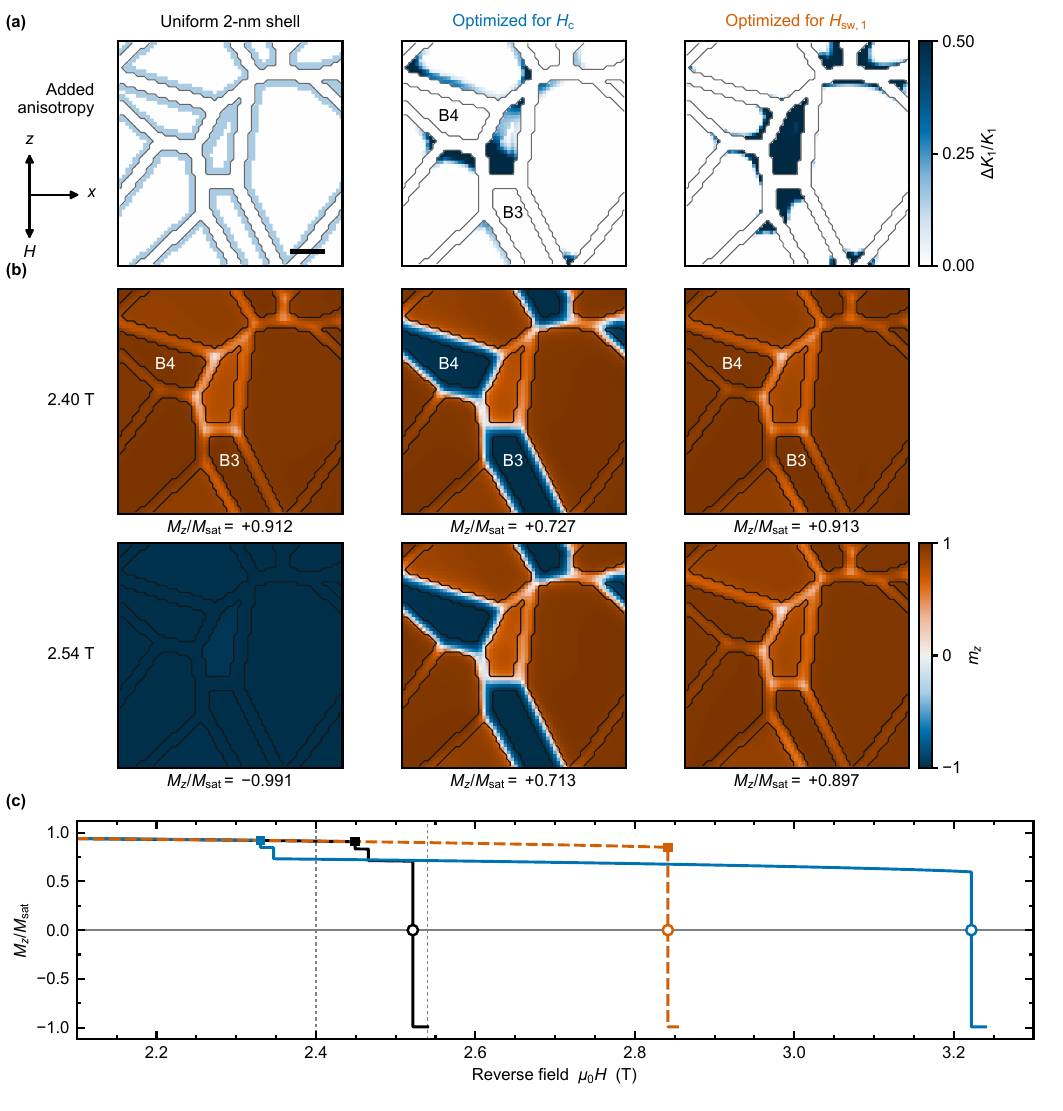}
\caption{\label{fig:design}Effect of the design target on magnetization reversal at fixed total added anisotropy.
(a) Anisotropy increment in sample~B at $y=17.5$~nm for a 2-nm shell and two optimized designs. The field points along $-z$. Scale bar, 10~nm.
(b) Longitudinal component $m_z$ in the same section at two fields. Numbers give $M_z/M_{\rm sat}$ for the whole sample.
(c) Demagnetization curves colored as in (a). Squares and open circles mark $\Hone$ and $\Hc$, respectively. Dotted lines mark the fields in (b).}
\end{figure*}

\subsection{An earlier first jump and a higher coercivity}

In unmodified sample~B, all twelve grains reverse together. Grain B3 gives the largest initial gain in coercivity per joule of added anisotropy.
The design optimized for $\Hc$ nevertheless leaves both B3 and B4 unmodified [Fig.~\ref{fig:design}(a)].

By 2.40~T both grains have reversed in the $\Hc$ design, before any grain reverses in the 2-nm shell design.
At 2.54~T all twelve grains in the shell design have reversed, yet the $\Hc$ design retains 71\% of its saturation moment along the initial direction [Fig.~\ref{fig:design}(b) and Supplemental Movie~2].
The early reversals of B3 and B4 leave $M_z$ positive. The remaining ten grains receive the entire increment and reverse together at 3.222~T [Fig.~\ref{fig:design}(c)].
The ordering persists when we subdivide each cell into eight without reoptimizing, giving 2.515~T for the 2-nm shell and 3.163~T for the $\Hc$ design (Supplemental Note~5).

Thus in sample~B the optimized design splits the original jump and raises $\Hc$.

Delaying the first jump requires a different allocation. Optimizing $\Hone$ gives B3 the largest mean increment, and all grains reverse together at 2.841~T.
The 5\% threshold permits early reversal of B3 alone. The $\Hv$ design leaves B3 unmodified and strengthens B4, which reverses with the other ten grains at 2.991~T.

\subsection{Comparison across microstructures}\label{sec:across}

In seven 12-grain microstructures, including samples~A and~B, the design optimized for $\Hc$ gains 0.39--0.70~T in $\mu_0\Hc$ over the 2-nm shell from which the optimization starts, and 0.30--0.64~T over the best of the four reference designs (Supplemental Table~S3).
The first jump of this design can occur at a lower field than in the shell design, as in samples~A and~B, but still at a higher field than in the unmodified magnet. Where a single jump reverses the sample in both designs, the first jump is the coercive jump.

The best profile we found that depends only on depth below the grain surface captures 4--25\% of the gain over the 2-nm shell.
When we optimize one increment per 1-nm layer of cells, shared by all grains, the whole budget ends in the first layer for all three targets in all seven magnets (Appendix~\ref{app:design}).
This 1-nm shell, the thinnest on the grid, raises $\mu_0\Hc$ by 0.03--0.10~T over the 2-nm shell.

Allocating the entire increment by the initial ranking can give a smaller gain than a uniform increase throughout the grains.
It gives the best reference design in sample~B. In sample~A, where strengthening A6 changes the most sensitive grain [Fig.~\ref{fig:maps}(h)], the ranking raises $\mu_0\Hc$ by only 24~mT over the unmodified value, compared with 66~mT for a uniform increase.

The trade-off between $\Hv$ and $\Hc$ in sample~B (Table~\ref{tab:fields}) also occurs in two 96-grain magnets with weaker intergranular coupling.
Nd--Cu grain-boundary diffusion can lower the concentration of ferromagnetic elements in the material between grains~\cite{sepehriamin2013}.
In our simulations, reducing both the polarization and the exchange stiffness in the IGP and at triple junctions lets individual grains reverse in succession.
In samples~C and~L, switching the objective from $\Hc$ to $\Hv$ raises $\mu_0\Hv$ by 0.44 and 0.58~T and lowers $\mu_0\Hc$ by 0.05 and 0.14~T, respectively (Supplemental Note~6).

\subsection{Competition between reversal sites}\label{sec:kinks}

Competition between distant sites can limit the range over which a single gradient predicts $\Hc$.
In the $\Hc$ design of sample~B, we redistribute anisotropy along the gradient within 8~nm of the site in B7 where the coercive jump starts, keeping the total increment fixed (Supplemental Note~4).
Initially, $\Hc$ rises as predicted. The gain levels off as the largest share of the squared mode amplitude shifts from B7 to B0.
Even the nearest interior cell of B0 lies 23~nm from the center of the perturbed region.

For four directions of material change, finite differences confined to the same instability agree with Eq.~\eqref{eq:fold} to relative deviations of $10^{-7}$--$3\times10^{-7}$ (Appendix~\ref{app:fd}).
The initial gradient, however, predicts the gain only up to about 0.30~mT.
To account for such competition, the optimization combines gradients from several designs and maximizes the lowest of their predictions (Appendix~\ref{app:design}).

\section{Symmetry and the skyrmion elongation field}\label{sec:symmetry}

Equation~\eqref{eq:fold} relies on a coupling between the field and the critical mode, which symmetry can forbid.
Its denominator measures the change in magnetic moment along the field per unit amplitude of the critical mode.
When a magnetic bubble collapses, for example, contraction of its reversed core changes the net moment and the collapse field is a simple fold (Supplemental Note~7).
If symmetry forces this change to vanish, the field cannot drive the critical mode to first order. The equilibrium can then persist as it loses stability, as at a pitchfork bifurcation.

\begin{figure*}[!tp]
\centering
\includegraphics[width=\textwidth]{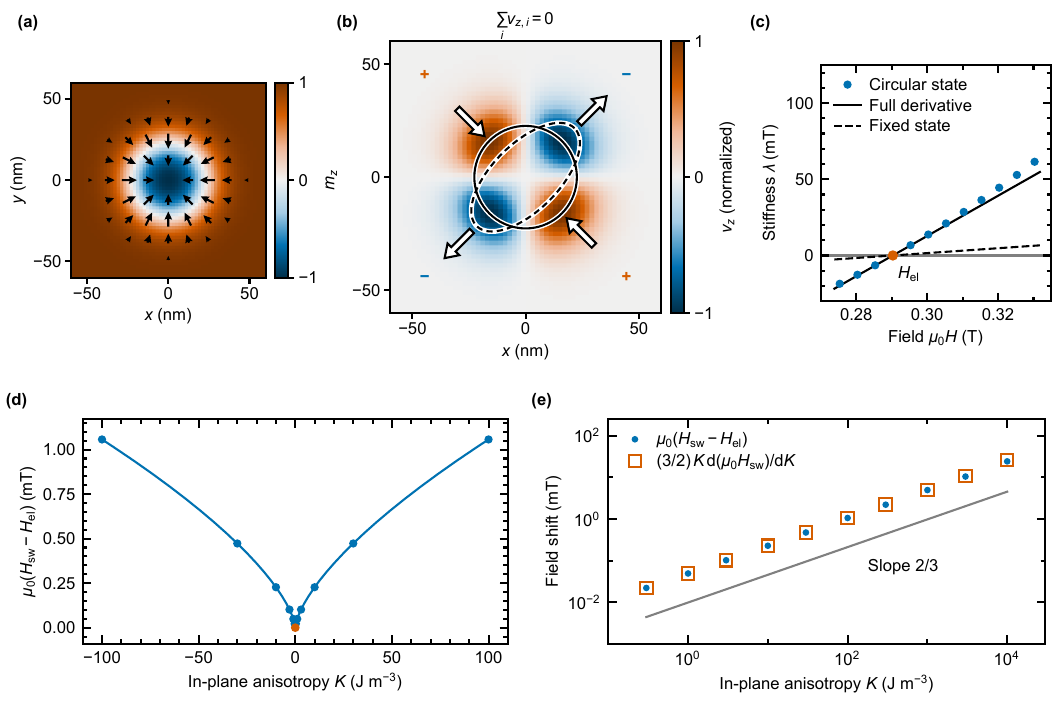}
\caption{\label{fig:skyrmion}Elliptic instability of an isolated skyrmion in a perpendicular magnetic field.
(a) Magnetization at $\Hel$. Color shows $m_z$ and black arrows show the in-plane component. (b) Normalized elliptic mode $v_z$ with signs marking the lobes and white arrows showing core expansion and contraction. Solid and dashed contours sketch $m_z=0$ before and after an exaggerated displacement.
(c) Mode stiffness $\lambda$ for the circular state (blue circles). The solid and dashed lines give the slopes at $\Hel$ (orange point) with and without the change in skyrmion shape, respectively.
(d) Shift in switching field for in-plane anisotropy $K$ favoring one diagonal ($K>0$) or the other ($K<0$). The curve interpolates the computed points (circles) in $|K|^{2/3}$.
(e) Field shift (circles) and its derivative multiplied by $(3/2)K$ (squares) for $K>0$. They coincide for a power law of exponent $2/3$ (gray line).}
\end{figure*}

Consider an isolated skyrmion, a localized pattern of spins that wind around a reversed core in a chiral film.
Here $H$ is the field normal to the film. As we decrease it, the nearly circular skyrmion becomes unstable to elongation into a stripe~\cite{bogdanov1994,lin2014,schutte2014}.
We denote this instability field in the symmetric film by $\Hel$. It marks a change in the stability of the texture, with no requirement that the net magnetization change sign.

The elliptic mode stretches the skyrmion along one diagonal and contracts it along the other [Figs.~\ref{fig:skyrmion}(a) and \ref{fig:skyrmion}(b)]. A $90^\circ$ rotation preserves the circular state and reverses this distortion.
The first-order changes in perpendicular moment therefore cancel both in a rotationally invariant continuum and on the square grid.

The square grid does distinguish elongation along the diagonals from elongation along its axes. The two instability fields differ by 1.5~mT.
On decreasing the field, the stiffness $\lambda$ of the diagonal mode crosses zero first, varying linearly near $\mu_0\Hel=0.2903$~T.

For a parameter change preserving the symmetry, differentiating the condition $\lambda(\Hel,p)=0$ along the symmetric branch gives
\begin{equation}
 \frac{\dd\Hel}{\dd p}
  =-\frac{\dd\lambda/\dd p}{\dd\lambda/\dd H}.
 \label{eq:symfield}
\end{equation}
Both derivatives on the right include the response of the skyrmion.
To account for the change in shape without solving for it separately for each parameter, we introduce one auxiliary vector $\bm w$, called the adjoint. For $\zeta=p$ or $H$,
\begin{align}
 \frac{\dd\lambda}{\dd\zeta}&=\partial_\zeta\lambda-
 \ip{\bm w}{\partial_\zeta\nabla_{\bm m}E},\nonumber\\
 \Ht\bm w&=P\,\partial_{\bm m}\lambda .
 \label{eq:adjoint}
\end{align}
We solve for $\bm w$ among rotations of the spins that preserve the fourfold symmetry. This restriction excludes the elliptic mode of zero stiffness and makes the solution unique.

The change in skyrmion shape accounts for 88\% of the slope $\dd\lambda/\dd H$ [Fig.~\ref{fig:skyrmion}(c)].
Including it gives agreement with finite differences to within $4\times10^{-6}$.

The derivative of $\Hel$ with respect to local perpendicular anisotropy has the fourfold pattern of the squared mode (Supplemental Note~7).
We use this derivative to distribute an average of $300$~J~m$^{-3}$ of perpendicular anisotropy over the film. The skyrmion then remains stable against elongation down to a lower field.
The reduction in $\mu_0\Hel$ is 23.4~mT, compared with 0.35~mT for a uniform allocation.
Elongation along the grid axes then sets the stability limit in place of elongation along the diagonals.

An in-plane anisotropy $K$ favoring one diagonal of the film over the other breaks this symmetry.
Let $q$ be the signed amplitude of the elliptic mode, with opposite signs for elongation along the two diagonals. The energy now admits a term proportional to $-Kq$.
The metastable branch ends at a fold with $\Hsw(K)>\Hel$ (Supplemental Note~7 and Movie~3).

To find how far the fold moves, we expand the energy near the symmetric instability as $aq^2/2-|b|q^4/4-\eta q$.
Here $a\propto H-\Hel$ is the stiffness, $b<0$ the quartic coefficient, and $\eta\propto K$ the bias.
Because $b$ is negative, the equilibria that branch off at $\Hel$ are energy barriers on the metastable side, and the bias makes one of them merge with the minimum.
Stationarity and zero curvature require $a=3|b|q^2$ and $\eta=2|b|q^3$.
Eliminating $q$ gives two branches that meet at a sharp point, or cusp, at $K=0$~\cite{hutchinson1970,thompson1973},
\begin{equation}
 \Hsw(K)-\Hel\ \propto\ |K|^{2/3}.
 \label{eq:cusp}
\end{equation}
A $90^\circ$ rotation exchanges the diagonals and maps $K$ to $-K$, so the two sides of the cusp in Fig.~\ref{fig:skyrmion}(d) mirror each other.
The origin of the cusp is apparent if we retain the mode amplitude $q$. The fold traces a smooth curve in $(q,K,\Hsw)$ with $K\propto q^3$ and $\Hsw-\Hel\propto q^2$. Projecting out $q$ gives the cusp in the field versus anisotropy plane.
The two-thirds law for skyrmion elongation has the same origin as the cusp on the switching-field curve of a uniformly magnetized particle (the Stoner--Wohlfarth astroid, Appendix~\ref{app:bench}).

For $K$ between 0.3 and 100~J~m$^{-3}$ the slopes between successive points on the log--log plot of $\Hsw-\Hel$ against $K$ are 0.667--0.668 [Fig.~\ref{fig:skyrmion}(e)].
The slope increases at larger $K$, reaching 0.699 between 3000 and $10\,000$~J~m$^{-3}$.
For small nonzero $K$, Eq.~\eqref{eq:fold} gives the derivative of the switching field, whose magnitude diverges as $|K|^{-1/3}$ on approach to the symmetric point.
Thus the same texture has an ordinary derivative for symmetry-preserving changes and no finite derivative at the symmetric point for this perturbation.

\section{Discussion}\label{sec:discussion}

In both systems studied here, the field of a collective instability responds to a local change in the material through the critical mode.
Whether the applied field couples to this mode decides how that field can be differentiated.
In the model magnets the mode changes the moment along the field, and projecting onto it gives the gradient of $\Hc$ for all cells [Eq.~\eqref{eq:fold}].
For the elongation of a skyrmion, symmetry forbids this coupling. The elongation field can still be differentiated for perturbations that preserve the symmetry, whereas an in-plane anisotropy that couples linearly to the mode produces a cusp.

Maps of local nucleation and switching fields identify regions susceptible to reversal~\cite{gusenbauer2020,kulesh2026}.
The gradient of $\Hc$ tells us instead where adding anisotropy delays the jump that reverses the net moment and where it hastens it.
The distinction matters even for grains that reverse together. Their final orientations do not reveal the initial spin rotations that determine the signs of their anisotropy derivatives.

Coercivity and the onset of reversal can move in opposite directions.
The design optimized for $\Hc$ can have a higher coercivity than the 2-nm shell but an earlier first jump.
In sample~B it leaves grains B3 and B4 unmodified. Their early reversal leaves the net moment positive, and the other ten grains receive the entire increment (Fig.~\ref{fig:design}).
Conversely, a large enough increase in the anisotropy of the grain of sample~A that reverses first removes the early jump but lowers $\Hc$ (Sec.~\ref{sec:competition}).

For grain-boundary diffusion of dysprosium, these results suggest that the depth profile of the enrichment does not by itself determine the gain in coercivity.
In all seven 12-grain magnets, the best profile we found that depends on depth alone was the 1-nm shell, which gave a lower coercivity than the design optimized cell by cell (Sec.~\ref{sec:across}).
The position along a grain surface can matter as well.
In unmodified sample~B, cells D and E in Fig.~\ref{fig:maps}(c) both lie in the 1-nm shell of B3, yet increasing $K_1$ raises $\Hc$ in D and lowers it in~E.

The optimized designs are not processing recipes.
They specify the increment cell by cell, whereas in a diffusion treatment the transport of dysprosium constrains where the anisotropy can be increased.
The comparison in Sec.~\ref{sec:design} also fixes the volume integral of the anisotropy increment. Two treatments with the same dysprosium uptake need not give the same integral.

The model magnets also differ from real ones in scale.
In the 12-grain magnets the mean grain volume before the boundary layers are introduced corresponds to a sphere 35~nm in diameter, and in sample~B the 1-nm shell occupies 18\% of the total grain-interior volume.
A tomographic reconstruction of a hot-deformed Nd--Fe--B magnet shows platelets that are on average 363~nm wide and 97~nm thick~\cite{bolyachkin2024}. A 1-nm shell on a disk of this size would occupy about 3\% of its volume.
The gains in Table~\ref{tab:fields} therefore cannot be extrapolated directly to such a magnet.

Finally, all calculations describe quasistatic reversal without thermal activation.
Relaxation after one jump can affect the field of the next. With precession included, the seven $\Hc$ designs still give higher coercivity than all four reference designs without reoptimization (Supplemental Note~6).
In these calculations the temperature of the magnet enters only through the values of $K_1$, $\Ms$, and $A$. With their values at another temperature, the critical state and mode must be recomputed, and Eq.~\eqref{eq:fold} then gives the derivative of the field at which metastability is lost. Thermal activation can induce reversal before the loss of metastability~\cite{suess2011,fischbacher2018}, so measured switching fields depend on temperature and sweep rate. Their derivatives also involve the change in the energy barrier to reversal.

A test should therefore start from a real microstructure and from a model of the treatment.
Tomography gives the three-dimensional grain structure of a specimen~\cite{bolyachkin2024,kulesh2026}. Elemental maps of the same specimen near grain boundaries, as obtained for a sintered magnet after dysprosium diffusion~\cite{itakura2020}, could constrain a model of the diffusion.
Given the composition dependence of $K_1$, $\Ms$, and $A$, the model would specify how a small change in treatment alters each parameter locally. Weighting these changes by the corresponding derivatives and summing over cells gives the predicted shift of each reversal field.
Repeating the calculation with the concentration averaged at each depth within each grain would isolate the contribution of variations along the grain surfaces.

The calculation could then guide the search for two treatments with the same dysprosium uptake, one giving the higher coercivity and the other the later onset of reversal.
The gradients rank small changes in treatment, but each candidate still requires a new field sweep because a finite change can transfer the instability to another site (Secs.~\ref{sec:competition} and \ref{sec:kinks}).
If the first irreversible jump is resolved, both fields can be read from demagnetization curves measured on matched specimens at the same temperature and sweep rate.
Such an experiment would test whether redistributing dysprosium can raise coercivity while lowering the field at which reversal begins.

\begin{acknowledgments}
This work was supported by ABCI 3.0, provided by AIST and AIST Solutions.
\end{acknowledgments}

\appendix
\section{Micromagnetic systems and discretization}\label{app:model}

\subsection{Energy and boundary conditions}

The discretization uses cell-centered magnetization on a regular grid of cuboids~\cite{vansteenkiste2014}.
Exchange couples nearest neighbors through the harmonic mean of the two exchange stiffnesses~\cite{heistracher2022}.

For a finite sample we convolve with the Newell demagnetizing tensor~\cite{newell1993} by zero-padded fast Fourier transforms.
Periodic samples have exchange bonds across each face of the box and use a Fourier-space demagnetizing tensor without padding.
For cell dimensions $d_c$ its components are
\begin{equation}
 N_{ab}(\bm q)=\sum_{\bm G}\frac{k_a k_b}{k^2}
 \prod_c \mathrm{sinc}^2(k_c d_c/2),
 \qquad \bm k=\bm q+\bm G ,
\end{equation}
where $\bm q$ is a wave vector on the grid, $\bm G$ is a reciprocal lattice vector of the cells, and $\mathrm{sinc}\,x=\sin x/x$.
The macroscopic boundary condition determines the $\bm k=0$ term~\cite{durhuus2026}.
We set it to zero, as for a closed magnetic circuit, so the applied field in the periodic problem is the internal field.
A nonzero macroscopic demagnetizing tensor would also affect stability.

We implement the energy and effective field in double precision in PyTorch~\cite{paszke2019}, with differentiable material parameters.

\subsection{Polycrystals}

The 12-grain magnets, including samples A and B, are periodic along all three axes.
To divide a 64-nm cube into 12 grains, we assign each cell to the grain that minimizes the squared distance to its center minus a weight for that grain (weighted Voronoi construction~\cite{aurenhammer1987}).
We adjust the weights to obtain target volumes~\cite{bourne2020} drawn from a lognormal diameter distribution with standard deviation 0.3 in the logarithm of the diameter.
Easy axes are drawn from a Gaussian cone of $9^\circ$ standard deviation about $z$.
The seven 12-grain samples, labeled A, B, and D to H, differ in their randomly generated grain centers, target volumes, and easy axes. The number in each grain label is its fixed index within the sample, starting at zero.
They serve as examples and not as a statistical ensemble of microstructures. Samples B, D, E, and F reverse in a single jump without added anisotropy. We chose them so that no grain occupies less than 2\% of the sample volume and the fold is isolated, with a second eigenvalue above 0.19~T at the fold. We use sample~B as the main example of design because the three targets lead to different designs in it. In samples A, G, and H one grain reverses first.

The grain parameters are $\mu_0\Ms=1.61$~T, $A=8$~pJ~m$^{-1}$, and $K_1=4.36$~MJ~m$^{-3}$~\cite{bolyachkin2024}.
On the $64^3$ grid of 1-nm cells the boundary layers extend two cells into each grain. We assign a boundary cell to a triple junction if its $3\times3\times3$ neighborhood contains three or more grain labels and to the IGP otherwise.
We use $\mu_0\Ms=0.8$~T in the IGP and $0.4$~T at triple junctions, with $K_1=0$ in both regions.
The exchange stiffness in both soft phases scales as $\Ms^2$, relative to the grain value.
To map the response to an increase from $K_{1,i}=0$ in the boundary layers, we use the easy axis of the grain assigned to that cell before forming the layers.
In sample~B, grain interiors, the IGP, and triple junctions occupy 69\%, 26\%, and 4\% of the volume, respectively.
We refine the grid by subdividing every cell while preserving the phase geometry. Supplemental Note~5 gives the dependence of the coercive field, its derivatives, and the designs on the cell size.

The scaling series uses 2-nm cells, with 12 grains per $48^3$ cells rounded to the nearest integer and a minimum of 12 grains.
The four 96-grain cases use a 192-nm cube with 2-nm cells and one intergranular cell layer on each side of a boundary.
This spacing exceeds the grain anisotropy length $\sqrt{A/K_1}=1.35$~nm.
We label the three 96-grain samples C, K, and L.

For sample~K we compare the original soft phases with weaker phases of $\mu_0\Ms=0.3$~T in the layers and $0.15$~T at junctions.
Samples~C and~L use the weaker phases.
The exchange stiffness changes with $\Ms$ in this comparison.

The bicrystal has $32\times16\times16$ cells of side 2~nm with free surfaces and a 4-nm layer of the intergranular phase between grains.
The two easy axes make angles of $10^\circ$ and $25^\circ$ with $z$.
In this two-grain model we vary the anisotropy of the $10^\circ$ grain and otherwise use the grain parameters of sample~B.

\subsection{Magnetic textures}

The chiral film has 256$\,\times\,$256 cells of side 2~nm in the plane, one cell through the thickness, and free edges.
It has $A=15$~pJ~m$^{-1}$, interfacial Dzyaloshinskii--Moriya constant $D=3$~mJ~m$^{-2}$, and $\Ms=580$~kA~m$^{-1}$.
The unperturbed calculation omits anisotropy and magnetostatics.
The field is normal to the film, with characteristic scales $L_D=4\pi A/D=62.8$~nm and $\mu_0H_D=D^2/(2A\Ms)=0.517$~T.
The perturbation of Fig.~\ref{fig:skyrmion}(d) adds $-K(m_u^2-m_w^2)$ with $u$ and $w$ along the two diagonals.

For the interfacial energy density $D[(\bm m\cdot\nabla)m_z-m_z\nabla\cdot\bm m]$, a nearest-neighbor bond contributes
\begin{equation}
 D\,S\,(\hat{\bm z}\times\hat{\bm r}_{ij})\cdot(\bm m_j\times\bm m_i),
\end{equation}
where $S$ is the shared face area and $\hat{\bm r}_{ij}$ points from cell $i$ to cell $j$.
Differentiating the discrete energy includes the free-edge boundary condition.

For the material of the standard problems~\cite{cortes2018}, the relative deviations in the canting at a free wire edge~\cite{rohart2013} are below $1.3\times10^{-3}$ and $3.5\times10^{-4}$ at 1 and 0.5~nm, respectively.
The disk calculation reproduces the 21.87-nm skyrmion radius of OOMMF and Fidimag, compared with 22.03~nm from the radial equation.

For bubble collapse we use a platelet of $128\times128\times17$ cells of side 4~nm, with $\Ms=400$~kA~m$^{-1}$, $K_1=0.3$~MJ~m$^{-3}$ along the normal, $A=10$~pJ~m$^{-1}$, and the magnetostatic field.
After relaxing a bubble with a Bloch wall at 20~mT, we increase the normal field in steps of 4~mT.
Finite-difference searches use relative perturbations of $10^{-3}$ and steps of 1~mT starting 4~mT below collapse.

\section{Locating and verifying a critical field}\label{app:search}

\subsection{Tangent Hessian and mode calculation}

We express the applied field magnitude $h=\mu_0H$ and the local effective field $\bm B=\mu_0\bm H_{\rm eff}$ in tesla.
The gradient of the discrete energy is $-M\bm B$, where $M$ contains the cell magnetic moments.
For the interactions used here $\bm B$ is the sum of a term linear in $\bm m$ and a term independent of it.
Writing $\bm B_{\rm lin}$ for its linear part, Eq.~\eqref{eq:hessian} gives the Hessian-vector product
\begin{equation}
 M^{-1}\Ht\bm w=(\bm m\cdot\bm B)\bm w-P\bm B_{\rm lin}[\bm w]
 \label{eq:hvp}
\end{equation}
for a tangent field $\bm w$, with the first product evaluated cell by cell.
Each application requires one evaluation of the linearized effective field.
Differentiating the energy twice gives the same product to roundoff.

Linearizing the magnetization dynamics gives normal modes about equilibrium~\cite{daquino2009,perna2022}. For a static instability we need eigenvectors of the energy Hessian, also used in saddle-point searches~\cite{muller2018}.
We seek the lowest eigenvalues of $M^{-1/2}\Ht M^{-1/2}$ for spin rotations in cells with $\Ms>0$. We use the locally optimal block preconditioned conjugate gradient algorithm~\cite{knyazev2001} with the identity preconditioner.
We use the $M$ inner product $\ip{\bm u}{M\bm v}$ to project out zero modes of continuous symmetries.
An example is the rotation of a pinned domain wall about the field axis.
The eigensolver tolerance is $10^{-6}$~T or smaller and $10^{-7}$~T within the fold iteration.
For design runs it is $10^{-5}$~T on approach to the fold and in the stability check.

\subsection{Field sweep and identification of a jump}

Starting from positive saturation, we minimize the energy at each field while keeping each spin at unit length. We choose the step size by the Barzilai--Borwein method~\cite{barzilai1988,exl2014}.
When the maximum torque $|\bm m_i\times\bm B_i|$ falls below $3\times10^{-4}$~T, we switch to a Newton iteration with conjugate gradients (Newton--CG) in the tangent space and converge to $10^{-6}$~T.
If a direction of zero or negative curvature is encountered, we return to the Barzilai--Borwein method.

The initial sweep uses 0.2~T steps in the polycrystals and 0.05~T steps in the large sample of Supplemental Fig.~S2. For Figs.~\ref{fig:maps}(g) and \ref{fig:maps}(h) and the additions to A3 in Sec.~\ref{sec:competition} we further subdivide steps in which any grain reverses.
Bisection from the last unswitched state brackets the jump to a relative width of $5\times10^{-5}$.

For $\Hc$ we detect a sign change in the longitudinal component of the normalized magnetization,
\begin{equation}
 \frac{M_z}{M_{\rm sat}}=
 \frac{\sum_i M_{{\rm s},i}V_i m_{z,i}}
      {\sum_i M_{{\rm s},i}V_i}.
\end{equation}
For $\Hv$ the monitored fraction is the combined interior volume of grains whose mean $m_z$ is negative, divided by the total grain-interior volume.

For $\Hone$ we use the full vector defined by the same average with $\bm m_i$ in place of $m_{z,i}$. The norm of its change must exceed a threshold.
To exclude reversible rotations we return to the previous field. We count the jump if relaxation fails to converge or if the change from the original vector still exceeds half the threshold.
The threshold is 0.02 for the 12-grain magnets and approximately 0.0042 for the 96-grain cases.
A change in jump size can affect which jump first exceeds the detection threshold.
For the seven unmodified 12-grain magnets we verified that thresholds of 0.005, 0.01, and 0.02 select the same jump.

\subsection{Reduced equations at a fold}

Within the field interval bracketing the selected jump we take up to ten more bisection steps, testing whether Newton--CG converges on the same metastable branch.
We use a torque tolerance of $10^{-3}$ times the field step, bounded between $10^{-11}$ and $10^{-7}$~T.
We compute the low modes at two or three nearby metastable states. We select them from the bisection steps at distances from the upper end of the interval that differ by factors of at least four, adding states at lower fields if necessary.
Extrapolating the field as a function of $\lmin^2$ to zero stiffness gives a first estimate of $\Hsw$.
The line in Fig.~\ref{fig:approach}(b) is a fit to the last four sampled states. Inside the 20-mT window the lowest stiffness agrees with the square-root law to within 7\% at the sampled fields.

We solve the augmented equations $\bm g=0$ and $\Ht\bm v=0$ with a normalized $\bm v$~\cite{moore1980}.
For a chosen displacement $q$ along the current critical mode and a given $h$, we equilibrate the remaining degrees of freedom by projecting out the mode in the $M$ inner product.
We divide the energy slope $\phi$ of Sec.~\ref{sec:motion} by $\ip{\bm v}{M\bm v}$ to express it in tesla. The fold is a common zero of the resulting slope $f$ and the stiffness $\lambda$, defined by
\begin{equation}
 f=-\frac{\ip{\bm v}{M\bm B}}{\ip{\bm v}{M\bm v}},
 \qquad \lambda=\lmin .
 \label{eq:reduced}
\end{equation}
In the reduced Newton step we use $\partial_q f=\lambda$ and $\partial_h f=-\ip{\bm v}{M\eH}/\ip{\bm v}{M\bm v}$.
We estimate the derivatives of $\lambda$ from its changes between nearby states.
Relaxing the orthogonal degrees of freedom and updating $\bm v$ after each step typically gives $|\lambda|<10^{-7}$~T and $|f|<10^{-10}$~T in two to four iterations.

If the iteration fails to locate a fold after an early stop, we can resume the bisection.
If the iteration still fails, the code can return an extrapolation to zero stiffness.

A check starting from the final mode and a random vector tests for additional unstable modes.
For 19 diagnostic searches covering the single particle, the pinned wall, three grids of sample~B, and the designs and controls, no additional instability was detected.
The residual slope implies a field correction $|f/\partial_h f|$ below $5\times10^{-14}$~T. The maximum torque stayed below $9\times10^{-9}$~T.
Of the two modes in the stability check, the larger residual of the eigenvalue equation exceeded the $10^{-6}$~T target in two of the 17 polycrystal tests, reaching $1.31\times10^{-4}$~T at most.
In every polycrystal check the residual was less than 0.3\% of the second eigenvalue at the same fold ($\lambda_2\geq 0.019$~T).

\subsection{Symmetry and the critical eigenvalue}\label{app:sym}

For a parameter-independent saturated state in a field along its easy axis, the critical field $H_{\rm N}$ follows from an eigenvalue crossing.
At zero eigenvalue, the Hellmann--Feynman derivative~\cite{fox1968} gives
\begin{align}
 \frac{\dd H_{\rm N}}{\dd p}
   &=-\frac{\partial_p\lmin}{\partial_H\lmin},\nonumber\\
 \partial_p\lmin
   &=\frac{\ip{\bm v}{(\partial_p\Ht)\bm v}}{\ip{\bm v}{M\bm v}} .
 \label{eq:pitchfork}
\end{align}
The derivative of the cell weights $M$ drops out because it multiplies $\lmin=0$.
We use reverse-mode automatic differentiation on the stiffness $\ip{\bm v}{\Ht\bm v}/\ip{\bm v}{M\bm v}$ (the Rayleigh quotient).
Degenerate transverse directions of the aligned single particle give the same derivative for symmetry-preserving changes of $K_1$ or $\Ms$.

For the skyrmion we follow the symmetric branch with Newton--CG, projecting onto states invariant under a $90^\circ$ rotation and symmetrizing after each step.
We restrict the eigenvalue calculation to modes that change sign under this rotation, including the elliptic mode.
We solve for its zero eigenvalue by a secant iteration to $|\lambda|<10^{-9}$~T.
The reflection across $x=y$ distinguishes modes aligned with the diagonals and with the axes.

For Eq.~\eqref{eq:adjoint} we differentiate the Rayleigh quotient with the mode projected onto the tangent space of the varied state.
We solve the adjoint equation by conjugate gradients to a relative residual of $10^{-10}$, retaining only spin rotations that preserve the symmetry.
For the map we vary the parameters equally in all cells related by rotations and reflections of the square.
We divide the resulting derivative by the number of cells in this group.
In locating the folds of the perturbed film we remove the two translational modes of the texture.

\subsection{Finite differences and timing}\label{app:fd}

For a direction $\delta p$ let $F(s)=\mu_0\Hc(p+s\,\delta p)$.
We use central differences $D_s=[F(s)-F(-s)]/(2s)$ at two step sizes. The combination $(4D_{s/2}-D_s)/3$ cancels the leading quadratic error (Richardson extrapolation) and gives an independent estimate for testing Eq.~\eqref{eq:fold}.
Each estimate requires four independent searches, each with a field sweep, bisection, and solution of the fold equations.
For Supplemental Table~S1 the relative steps are 0.25--2\%, with angular steps of $0.25^\circ$ and $1^\circ$ for the easy axes.
For a rotation of an easy axis we take the dot product of its gradient with the change in direction per radian.
The coupled IGP test uses steps of 0.5\% and 0.25\% in $\Ms$ with $A$ changed quadratically.
For uniform perturbations in the skyrmion test we use relative steps of $10^{-4}$.

\begin{figure}[!tb]
\centering
\includegraphics[width=85mm]{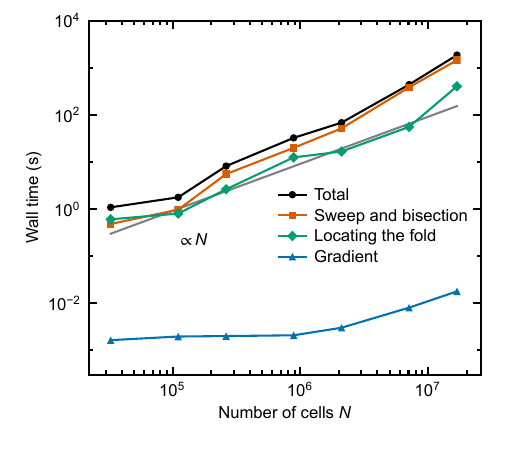}
\caption{\label{fig:cost}Computational cost of the coercivity gradient.
Wall time versus number of cells $N$ for periodic magnets with 2-nm cells (one NVIDIA H200, double precision).
Squares give the time for the sweep and bisection. Diamonds give the time to locate and verify the fold. Black circles give their sum, and triangles the additional time to evaluate the gradient. The gray line is proportional to $N$.}
\end{figure}

To check that each perturbation probes the same instability, we compare the initial and perturbed critical modes $\bm v_0$ and $\bm v$. We normalize both to unit length using the original cell moments as weights and define their overlap as $|\ip{\bm v_0}{M\bm v}|$.
For the 11 directions in Supplemental Table~S1, all 44 overlaps exceed 0.9999.

For the $\Hc$ design of sample~B, we test four perturbations of zero sum over the grain cells, normalized to unit maximum absolute component.
We halve the step successively, starting from one giving a predicted shift of 4~mT (five sizes) and 0.25~mT (six sizes).
No cell changes by more than $0.1K_1$.
We retain a pair only if the same grains have reversed before the jump and both mode overlaps exceed 0.99.
Ten bisections in the perturbation size bracket failure of this overlap test. We separately record the grain with the largest sum of $|\bm v_i|^2$ over its interior (Supplemental Fig.~S5).

We compare fixed samples and perturbations without thermal noise.
The scaling tests, the largest sample, and the single-grain and grid-refinement searches use one NVIDIA H200 per run. We use a CPU for the curves in Figs.~\ref{fig:events}(b) and \ref{fig:events}(c) and the derivative checks after strengthening A6 by 5\%. Other simulations use one Tesla V100 each.

The search time includes the sweep, bisection, mode calculations, Newton steps, and stability test.
For $N=3.3\times10^4$ to $1.7\times10^7$ cells (Fig.~\ref{fig:cost}), we differentiate with respect to $6N$ components, including three per easy axis before projection.
In the largest sample we repeat the approach to the jump. The sweep and bisection take 78\% of the search time.
The gradient time is the median of five evaluations after an initial call.

\begin{figure*}[!tp]
\centering
\includegraphics[width=\textwidth]{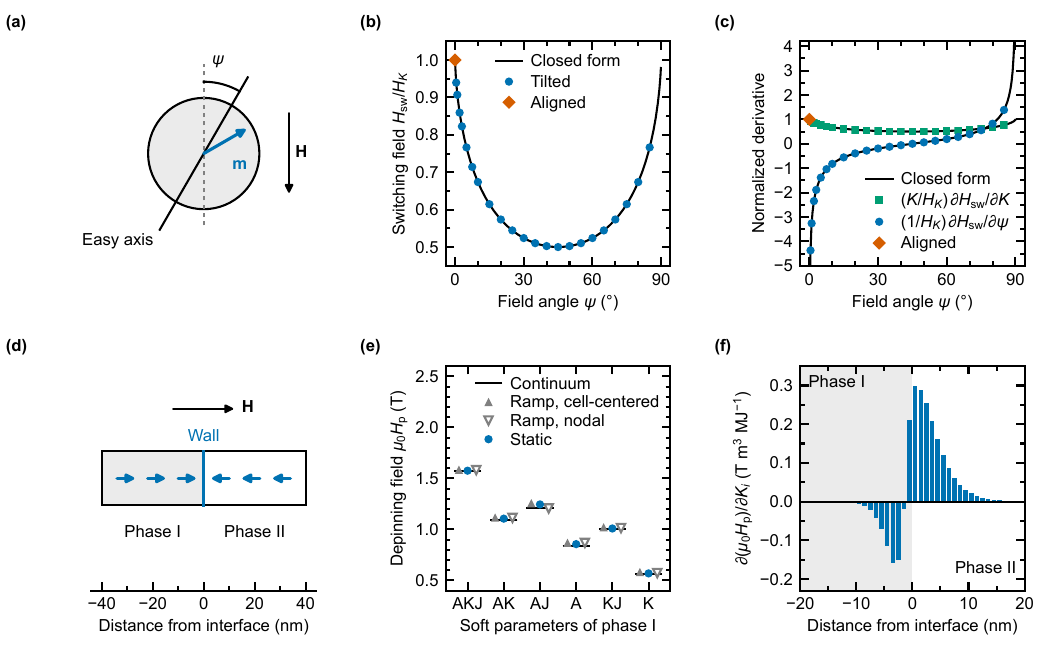}
\caption{\label{fig:analytic}Comparison with analytical results for coherent rotation and domain-wall depinning.
(a) Single-domain particle with field at an angle $\psi$ to the easy axis.
(b) Calculated switching field (circles) and Stoner--Wohlfarth result (line) in units of the anisotropy field $H_K=2K/(\mu_0\Ms)$.
(c) Normalized derivatives with respect to $K$ (squares) and $\psi$ in radians (circles), with analytical results (lines). Diamonds at $\psi=0$ give the field in (b) and its anisotropy derivative in (c).
(d) Domain wall pinned at the interface between phases I and II.
(e) Depinning field. Labels specify which of the exchange stiffness $A$, anisotropy $K$, and polarization $J=\mu_0\Ms$ have soft-phase values in phase I.
Bars show the continuum result, circles the static field for 1-nm cells, and triangles published results for field ramps on cell-centered (filled~\cite{heistracher2022}) and nodal (open~\cite{abert2025}) grids.
(f) Local anisotropy derivative of the depinning field versus distance from the interface for set AKJ.}
\end{figure*}

\section{Checks against analytic switching fields}\label{app:bench}

\subsection{Coherent rotation}

For a uniaxial single domain with anisotropy $K$ and field at angle $\psi$ to the easy axis, the Stoner--Wohlfarth switching field~\cite{stoner1948} is
\begin{equation}
 \Hsw=\frac{2K}{\mu_0\Ms}
 (\cos^{2/3}\psi+\sin^{2/3}\psi)^{-3/2}.
\end{equation}
We use one cell with $K=4.36$~MJ~m$^{-3}$ and $\mu_0\Ms=1.61$~T.
Between $0.5^\circ$ and $85^\circ$ the relative deviations are below $5\times10^{-12}$ for the field and $10^{-15}$ for its anisotropy derivative [Figs.~\ref{fig:analytic}(a)--\ref{fig:analytic}(c)].
The angular derivative, which vanishes at $45^\circ$, deviates by less than $8\times10^{-8}\,H_K$ per radian.
At large angles the longitudinal magnetization can cross zero before switching.

As $\psi\to0$, the angular derivative varies as $\psi^{-1/3}$.
At alignment Eq.~\eqref{eq:pitchfork} gives both derivatives of the nucleation field~\cite{brown1957}, with respect to $K$ and $\Ms$, to machine precision.

\subsection{Domain-wall depinning}

We use an $80\times1\times1$~nm$^3$ rod with an interface at $x=40$~nm, no magnetostatics, and both field and easy axis along the rod~\cite{heistracher2022}.
Phase II has $(A,K_1,\mu_0\Ms)=(10~{\rm pJ\,m^{-1}},1~{\rm MJ\,m^{-3}},1~{\rm T})$.
For phase I we replace the indicated entries by $2.5$~pJ~m$^{-1}$, $0.1$~MJ~m$^{-3}$, and $0.25$~T [Figs.~\ref{fig:analytic}(d)--\ref{fig:analytic}(f)].
With the wall at the interface we start at half the continuum depinning field~\cite{kronmuller2002}.

With 1-nm cells the static threshold is 10--14~mT below published values for field ramps on cell-centered grids~\cite{heistracher2022}.
The overshoot depends on ramp rate and damping.
The field and all six derivatives converge to the continuum values (Supplemental Note~5).
For set AKJ the derivative with respect to the anisotropy of each cell is positive on the phase-II side of the wall center and negative on the phase-I side, and decays within about one wall width of the interface [Fig.~\ref{fig:analytic}(f)]. Its sums over phases II and I differ from the continuum derivatives by 0.8\% and 2.0\%.

\section{Design algorithm}\label{app:design}

The design vector $\bm\kappa$ has one component $\kappa_i=\Delta K_{1,i}$ per grain cell.
The allowed designs $\mathcal C$ satisfy $0\le \kappa_i\le 0.5 K_1$ and $\sum_i V_i \kappa_i=0.05K_1\sum_i V_i$.
The 2-nm shell comprises the first two layers of face-sharing cells inside each grain on the 1-nm grid and the first layer on the 2-nm grid of the 96-grain cases.
For the depth profiles of Sec.~\ref{sec:across}, we optimize one increment per layer of cells and optionally require a nonincreasing profile.
The initial ranking in Table~\ref{tab:fields} fills cells in order of decreasing sensitivity up to their bounds.

Each design $\bm\kappa_k$ gives a field $F_k=F(\bm\kappa_k)$ and gradient $\bm d_k$.
We maximize the lowest of up to 40 linear predictions, penalizing distance from the best design $\bm\kappa_{\rm c}$ (proximal bundle method~\cite{kiwiel1990}),
\begin{equation}
 \min_k\left[F_k+\ip{\bm d_k}{\bm\kappa-\bm\kappa_k}+\delta_k\right]
       -\frac{\mu}{2}\|\bm\kappa-\bm\kappa_{\rm c}\|^2,\quad \bm\kappa\in\mathcal C ,
\end{equation}
where $\delta_k$ raises predictions below $F(\bm\kappa_{\rm c})$ at $\bm\kappa_{\rm c}$ to that value.

We compute the gradient weights $\omega_k\ge0$, $\sum_k\omega_k=1$, by sequential least squares programming in SciPy~\cite{virtanen2020}.
We project $\bm\kappa_{\rm c}+\mu^{-1}\sum_k\omega_k\bm d_k$ onto $\mathcal C$ in the Euclidean norm and update $\bm\kappa_{\rm c}$ on improvement.
Initially $\mu$ limits the largest unconstrained step to $0.25K_1$. If the gain is positive and reaches 10\% of the prediction, we multiply $\mu$ by 0.7 down to $5\times10^{-4}$ of its initial value.
If two or more consecutive trials fail this test, we double $\mu$ at each failure starting with the second.

We stop when the best design gains less than 1~mT over ten searches.
In the last five trials for sample~B, the predictions exceeded the best field so far by at most 3.0, 0.4, and 0.6~mT for $\Hc$, $\Hv$, and $\Hone$, respectively.
These differences give no bound on further gains if the instability changes.
For each locally optimized design we reevaluate all three fields and sample the demagnetization curve every 0.02~T.

\bibliography{refs}
\end{document}


\title{Supplemental Material for Differentiable Coercivity}
\author{Yu Miyazaki}
\affiliation{Preferred Networks, Inc., 1-6-1 Otemachi, Chiyoda-ku, Tokyo 100-0004, Japan}
\maketitle

\section*{Supplemental Note 1. Estimates of the coercivity derivative below the jump}

Section~III~A of the main text estimates the derivative of the coercive field from the response of an average magnetization $Y$ at a fixed field below the jump. Here we show why the error of such an estimate decreases only as the square root of the distance to the jump.
The notation follows the main text, with $\ip{\cdot}{\cdot}$ the sum of cellwise dot products and $M$ the diagonal matrix of the cell moments $M_{\mathrm{s},i}V_i$.

Let $h=\mu_0 H$, $h_{\rm c}=\mu_0\Hc$, and let $Y(\bm m,h,p)$ be a smooth observable.
For $\zeta=h$ or $p$, we distinguish its explicit partial derivative $\partial_\zeta Y$ at fixed $\bm m$ from its derivative $D_\zeta Y$ along the metastable equilibria.
At a stable state below the jump we solve one linear equation for an auxiliary vector $\bm a$ (the adjoint), $\Ht\bm a=P\,\partial_{\bm m}Y$.
It gives both derivatives needed for Eq.~(9) of the main text,
\begin{equation}
 D_\zeta Y = \partial_\zeta Y-\ip{\bm a}{\partial_\zeta\bm g},
 \qquad D_Y=-D_p Y/D_h Y .
\end{equation}

Normalize the mode of lowest stiffness by $\ip{\bm v}{M\bm v}=1$.
If the other eigenvalues stay bounded away from zero, expansion in generalized eigenmodes gives
\begin{equation}
 D_\zeta Y =
 -\frac{\ip{\partial_{\bm m}Y}{\bm v}\ip{\bm v}{\partial_\zeta\bm g}}{\lmin}
 +O(1).
\end{equation}
At a simple fold $\ip{\bm v}{\partial_h\bm g}\ne0$.
If $\ip{\partial_{\bm m}Y}{\bm v}$ has a nonzero limit, the common singular factor cancels in $D_Y$.
Both the regular terms and the variation of the mode and state then give corrections of order $\lmin\propto\sqrt{h_{\rm c}-h}$ to $\dd h_{\rm c}/\dd p$.
If the observable does not change to first order along the critical mode at the fold, the ratio need not recover this derivative.

In sample~B, for the perturbation of Fig.~3(a) of the main text, the errors at $10^{-6}$, $10^{-8}$, and $10^{-10}$~T below the fold are 18\%, 2.0\%, and 0.20\% for the cell mean of $m_z$ and 6.2\%, 0.69\%, and 0.07\% for the normalized moment $M_z/M_{\rm sat}$. Each hundredfold reduction in distance thus lowers the error about tenfold.

\FloatBarrier
\section*{Supplemental Note 2. Derivatives with respect to material parameters in sample~B}

\paragraph*{Finite-difference tests}
Table~\ref{tab:fd} compares the derivatives given by Eq.~(7) of the main text with finite differences of the coercive field for 11 perturbations of sample~B, which range from a change in a whole phase to a rotation of the easy axis of one grain.
Each finite-difference value is an extrapolation to zero step of central differences at two step sizes, with every coercive field located in a separate field sweep (Appendix~B).

\begin{table}[htbp]
\caption{\label{tab:fd}Finite-difference tests of the coercivity gradient in sample~B.
Derivatives of $\mu_0\Hc$ are per unit fractional change or, for easy-axis rotations, per radian.
IGP denotes the intergranular phase excluding triple junctions (TJ). The sum of squared mode amplitudes over a grain is largest in B3 and smallest in B10.}
\centering
\begin{tabular}{lccc}
\toprule
Perturbation & Eq.~(7) of the main text (T) & Finite difference (T) & Relative deviation \\
\midrule
$M_\mathrm{s}$, IGP & $-1.328018$ & $-1.328018$ & $9.9\times10^{-9}$ \\
$M_\mathrm{s}$, TJ & $-2.039737\times10^{-1}$ & $-2.039737\times10^{-1}$ & $2.1\times10^{-8}$ \\
$M_\mathrm{s}$, grains & $-4.563219\times10^{-1}$ & $-4.563220\times10^{-1}$ & $4.2\times10^{-8}$ \\
$K_1$, all grains & $+1.166709$ & $+1.166709$ & $1.1\times10^{-11}$ \\
$K_1$, grain B3 & $+8.569512\times10^{-1}$ & $+8.569512\times10^{-1}$ & $2.8\times10^{-8}$ \\
$K_1$, grain B10 & $+2.194240\times10^{-3}$ & $+2.194236\times10^{-3}$ & $1.8\times10^{-6}$ \\
$A$, grains & $+3.582175\times10^{-1}$ & $+3.582175\times10^{-1}$ & $3.1\times10^{-8}$ \\
$A$, IGP & $+5.317305\times10^{-1}$ & $+5.317305\times10^{-1}$ & $1.6\times10^{-8}$ \\
$A$, TJ & $+8.383455\times10^{-2}$ & $+8.383455\times10^{-2}$ & $1.3\times10^{-8}$ \\
Easy axis, grain B3 & $-1.485020\times10^{-1}$ & $-1.485019\times10^{-1}$ & $5.7\times10^{-7}$ \\
Easy axis, grain B10 & $-9.829844\times10^{-3}$ & $-9.829832\times10^{-3}$ & $1.2\times10^{-6}$ \\
\bottomrule
\end{tabular}
\end{table}

\paragraph*{Sum rule}
Let $K$, $A$, and $\Ms$ denote the spatial distributions of the anisotropy constant $K_1$, exchange stiffness, and saturation magnetization in the energy $E(\bm{m};K,A,\Ms,H)$.
Exchange and anisotropy energies are linear in $A$ and $K$, the magnetostatic energy is quadratic in $\Ms$ and the Zeeman energy is linear in $\Ms H$.
Therefore $E(\bm{m};sK,sA,\sqrt{s}\Ms,\sqrt{s}H)=s\,E(\bm{m};K,A,\Ms,H)$ for every configuration.
It follows that the scaled system has the same equilibria and the same stability at the scaled field, so every switching field, and with it the coercive field, obeys $\Hsw(sK,sA,\sqrt{s}\Ms)=\sqrt{s}\,\Hsw(K,A,\Ms)$.
Differentiating at $s=1$ gives the sum rule
\begin{equation}
\sum_i\left(K_{1,i}\frac{\partial\Hc}{\partial K_{1,i}}+A_i\frac{\partial\Hc}{\partial A_i}+\frac{1}{2}M_{\mathrm{s},i}\frac{\partial\Hc}{\partial M_{\mathrm{s},i}}\right)=\frac{1}{2}\Hc .
\label{eq:sumrule}
\end{equation}
The easy axes do not enter.

For sample~B the sums for $K_1$, $A$, and $\Ms$ over the phases in Table~\ref{tab:fd}, before multiplying the last by $1/2$, are $0.509$, $0.425$, and $-0.867$ in units of $\Hc$.
The left-hand side divided by $\Hc$ is 0.5000.

A relation $\Hc=\alpha H_K-N_\mathrm{eff}\Ms$ with anisotropy field $H_K=2K_1/(\mu_0\Ms)$ and constant coefficients~\cite{kronmuller1988} contains no exchange stiffness and satisfies Eq.~\eqref{eq:sumrule} with the first and last terms alone.
In sample~B these two terms add up to $0.08\,\Hc$ instead of $0.5\,\Hc$, so no constant $\alpha$ and $N_\mathrm{eff}$ reproduce the coercive field together with its derivatives with respect to $K_1$ and $\Ms$.

\begin{figure}[htbp]
\centering
\includegraphics[width=\linewidth]{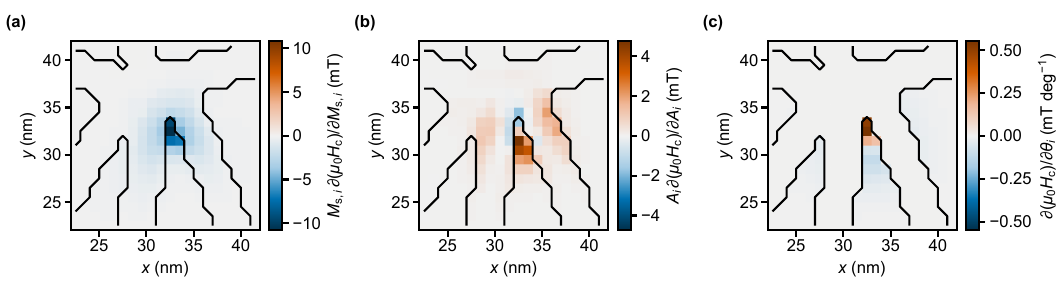}
\caption{\label{fig:material}Spatial distribution of coercivity derivatives near the reversal site in sample~B.
Each map shows a 20-nm square centered on the region in Fig.~4(b) of the main text. Black lines outline the boundary layers.
(a),(b) Derivatives $p_i\,\partial(\mu_0\Hc)/\partial p_i$ for fractional changes in the local saturation magnetization ($p_i=M_{{\rm s},i}$) and exchange stiffness ($p_i=A_i$), respectively. (c) Change in $\mu_0\Hc$ per degree of rotation of the local easy axis about $y$.}
\end{figure}

\paragraph*{Local derivatives}
Figure~\ref{fig:material} maps the derivatives with respect to the local saturation magnetization, exchange stiffness, and easy-axis orientation around the site in grain B3 where reversal starts.
Near this site a local increase in $\Ms$ lowers $\Hc$. A larger $A$ generally raises $\Hc$ by coupling the rotating spins more strongly to spins that have turned less.

\FloatBarrier
\section*{Supplemental Note 3. Local and grain sensitivities to anisotropy}

\begin{figure}[htbp]
\centering
\includegraphics[width=.75\linewidth]{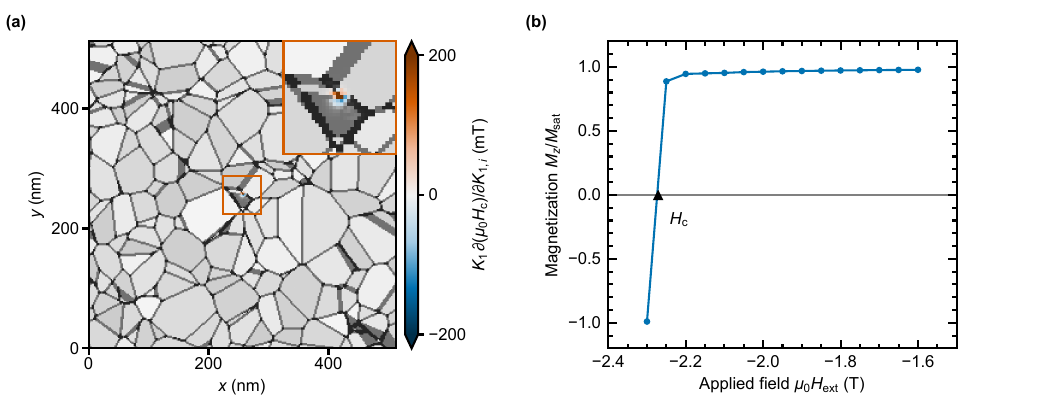}
\caption{\label{fig:large}Magnetization reversal in a periodic magnet with 1820 grains and $1.7\times10^{7}$ cells.
(a) Sensitivity of coercivity to local anisotropy in a section through the reversal site. The inset enlarges the 64-nm square outlined in orange. The color scale is clipped at $\pm200$~mT.
(b) Demagnetization curve sampled at 0.05-T intervals for an applied field $H_{\rm ext}=-H$. The triangle marks the coercive jump.}
\end{figure}

\paragraph*{A magnet with 1820 grains}
The largest magnet that we treat is a periodic cube of side 512~nm with 1820 grains and $1.7\times10^{7}$ cells of 2~nm (Fig.~\ref{fig:large}).
Before the coercive jump at $\mu_0\Hc=2.271$~T, 3\% of the grain-interior volume has reversed, and six grains remain unreversed after it.
The sensitivity to local anisotropy is nevertheless concentrated near the site where this jump starts. The 1\% of grain-interior cells with the largest $K_1\,\partial(\mu_0\Hc)/\partial K_{1,i}$ contribute 2931 of the 3021~mT obtained by summing all positive values.
Movie~1 shows the reversal.

\begin{figure}[htbp]
\centering
\includegraphics[width=\linewidth]{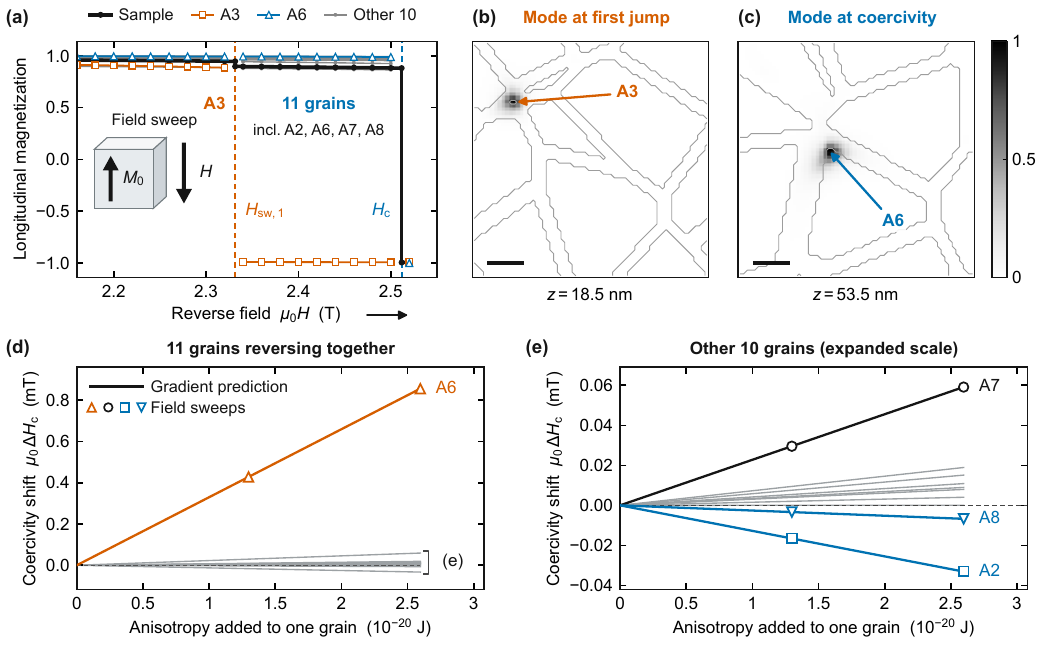}
\caption{\label{fig:response}Magnetization reversal and coercivity shifts for anisotropy changes in individual grains of sample~A.
(a) Demagnetization curves of the entire sample (black, $M_z/M_{\rm sat}$) and of the twelve grains (mean $m_z$ in each grain interior). The jump fields $\Hone$ and $\Hc$ were determined independently of the 0.02-T sampling grid.
(b),(c) Amplitude of the critical mode at $\Hone$ and $\Hc$, respectively, normalized to its maximum at each jump. The sections pass through the maxima in A3 and A6 (arrows). Gray lines outline the boundary layers. Scale bars, 10~nm.
(d) Coercivity shift for a uniform increase in anisotropy in one of the eleven grains reversing at $\Hc$. Lines give the predictions of Eq.~(12) of the main text and symbols denote independent sweeps from saturation.
(e) Expanded vertical scale for the ten grains other than A6. The rightmost points for A6 in (d) and A2 in (e) correspond to Figs.~1(b) and 1(c) of the main text, respectively.}
\end{figure}

\paragraph*{Grains of sample~A}
Figure~\ref{fig:response} shows the two instabilities and the responses of all eleven grains that reverse at coercivity in sample~A.
Grain A3 reverses at the first jump, where the critical mode peaks in A3, and the other eleven grains reverse at coercivity, where it peaks in A6 [Figs.~\ref{fig:response}(a)--\ref{fig:response}(c)].
For equal additions of anisotropy to one grain at a time, Eq.~(12) of the main text predicts a positive coercivity shift for nine of these eleven grains and a negative shift for A2 and A8 [Figs.~\ref{fig:response}(d) and \ref{fig:response}(e)].
Independent sweeps from saturation for additions of $1.30\times10^{-20}$ and $2.60\times10^{-20}$~J to A6, A7, A8, or A2 follow these predictions. For the larger addition the shifts differ from the predictions by at most 0.7\%.

\paragraph*{Origin of the negative response in A2}
Section~IV~B of the main text separates the contributions of exchange and of the demagnetizing field to the negative response of A2.
Let subscripts $g$ and $r$ denote the interior of A2 and the rest of the magnet. In the equation $\Ht\bm v=0$ only exchange and the demagnetizing field couple the two regions.
For the displacement $\bm v_r$ of the surrounding spins in the critical mode, we solve
\begin{equation}
 \Ht_{gg}\bm v_g^{(\nu)}=-\Ht_{gr}^{(\nu)}\bm v_r,
 \qquad \nu\in\{\mathrm{ex},\mathrm{d}\}.
\label{eq:split}
\end{equation}
Both equations use the full block $\Ht_{gg}$. This block is positive definite on the tangent planes because the only zero mode extends outside A2.
The two solutions sum to $\bm v_g$. We insert them separately in the numerator of Eq.~(11) of the main text, retaining the full mode in the denominator.
On the 1-nm grid the exchange and demagnetizing contributions to the derivative of $\mu_0\Hc$ with respect to $\ln K_1$ in A2 are $-27.94$ and $-6.69$~mT, respectively.

\paragraph*{The first jump and the coercive jump}
Table~\ref{tab:grain} compares the first jump and the coercive jump in eleven unmodified magnets.
A grain counts as reversing at coercivity if its mean $m_z$ is nonnegative immediately before the coercive jump and negative immediately after it.
In all seven magnets that reverse in stages, the magnitude of the ratio $R$ of Eq.~(13) of the main text is below 1\%, and $R$ is negative in sample~G and in sample~K at $J=0.8$~T.

\begin{table}[htbp]
\caption{\label{tab:grain}Grain sensitivities at the first jump and at coercivity in unmodified magnets.
Each magnet is identified by its grain count $n$, sample label (Appendix~A), and intergranular polarization $J$. The quantities $J$, $h_1=\mu_0\Hone$, and $h_{\rm c}=\mu_0\Hc$ are in tesla.
The grain indices $j_1$ and $j_{\rm c}$ (starting at zero) maximize the first-order increases in $h_1$ and $h_{\rm c}$, respectively, for equal additions of anisotropy.
The signed ratio $R=S^{(\rm c)}_{j_1}/S^{(\rm c)}_{j_{\rm c}}$ of their coercivity sensitivities is given in percent.
Of the $n_{\rm jump}$ grains reversing at coercivity, $n_{-}$ have a negative coercivity sensitivity.
The blocks group the 12-grain magnets by whether they reverse in a single jump or in stages, followed by the four 96-grain cases.}
\centering
\footnotesize
\begin{tabular}{rrrrrrrrrr}
\toprule
$n$ & Sample & $J$ & $h_1$ & $h_{\rm c}$ & $j_1$ & $j_{\rm c}$ & $R$ (\%) & $n_{\rm jump}$ & $n_{-}$\\
\midrule
12 & B & 0.8 & 2.2927 & 2.2927 & 3 & 3 & $100$ & 12 & 1 \\
12 & D & 0.8 & 2.6933 & 2.6933 & 8 & 8 & $100$ & 12 & 0 \\
12 & E & 0.8 & 2.4075 & 2.4075 & 1 & 1 & $100$ & 12 & 2 \\
12 & F & 0.8 & 2.3960 & 2.3960 & 9 & 9 & $100$ & 12 & 2 \\
\midrule
12 & G & 0.8 & 2.2315 & 2.4857 & 9 & 0 & $-0.185$ & 10 & 4 \\
12 & A & 0.8 & 2.3315 & 2.5117 & 3 & 6 & $+0.872$ & 11 & 2 \\
12 & H & 0.8 & 2.3175 & 2.6735 & 7 & 1 & $+0.0634$ & 11 & 0 \\
\midrule
96 & K & 0.8 & 2.3138 & 2.3601 & 74 & 52 & $-0.00566$ & 90 & 41 \\
96 & K & 0.3 & 3.2694 & 3.7545 & 74 & 0 & $+0.0288$ & 28 & 10 \\
96 & L & 0.3 & 3.5331 & 3.8419 & 42 & 23 & $+0.0546$ & 54 & 23 \\
96 & C & 0.3 & 3.3850 & 3.8264 & 56 & 64 & $+0.12$ & 33 & 19 \\
\bottomrule
\end{tabular}
\end{table}

\FloatBarrier
\section*{Supplemental Note 4. Competition between reversal sites}

When either of two sites can initiate the reversal that sets coercivity, the lower of their two instability fields is $\Hc$. The gradient computed for one site then predicts $\Hc$ only until the other site takes over. We show this for a bicrystal and for the $\Hc$ design of sample~B.

\begin{figure}[htbp]
\centering
\includegraphics[width=\linewidth]{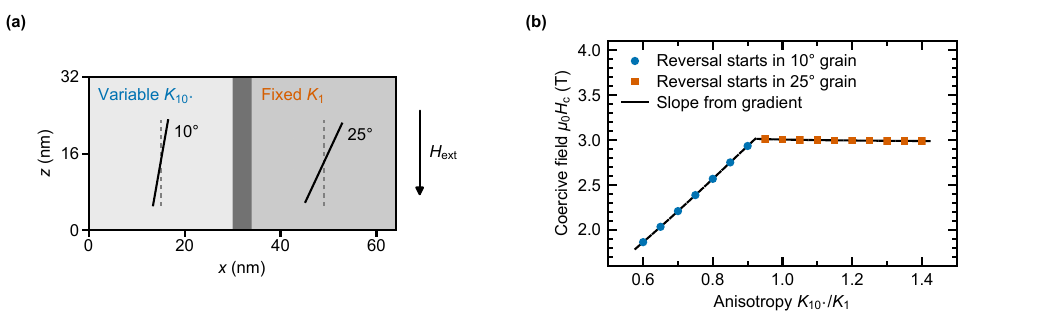}
\caption{\label{fig:bicrystal}Competition between reversal sites in a bicrystal.
(a) Two grains separated by a 4-nm soft magnetic layer. The easy axes are tilted by $10^\circ$ and $25^\circ$ from $z$. The applied field points along $-z$.
(b) Coercive field versus the anisotropy constant $K_{10^\circ}$ of the $10^\circ$ grain with that of the $25^\circ$ grain fixed at $K_1$. Reversal starts in the $10^\circ$ grain (circles) or the $25^\circ$ grain (squares). Short lines show the slopes calculated from the gradient.}
\end{figure}

\paragraph*{Competition in a bicrystal}
In the bicrystal of Fig.~\ref{fig:bicrystal} we vary the anisotropy constant $K_{10^\circ}$ of the grain whose easy axis is tilted by $10^\circ$ from $z$.
Increasing $K_{10^\circ}$ raises the coercive field until $K_{10^\circ}\simeq0.92\,K_1$. Reversal then starts in the $25^\circ$ grain and the sensitivity to $K_{10^\circ}$ nearly vanishes. Equation~(7) of the main text gives the local slope on each side.

\begin{figure}[htbp]
\centering
\includegraphics[width=\linewidth]{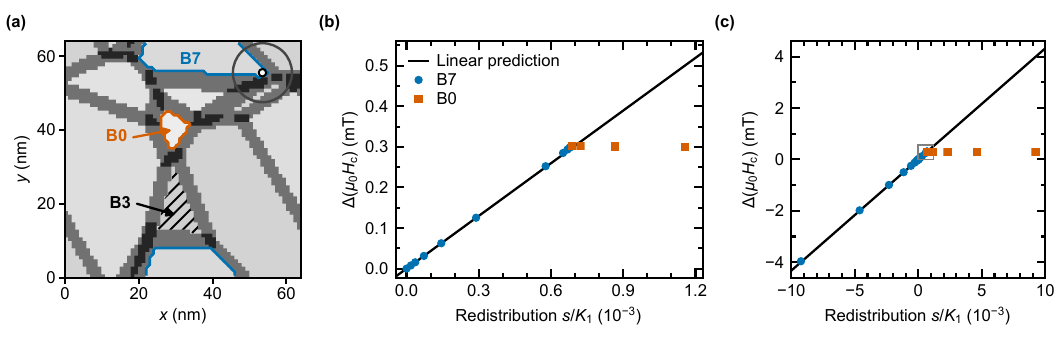}
\caption{\label{fig:kinks}Competition between two reversal sites in the $\Hc$ design of sample~B.
(a) Section at $z=17.5$~nm with the same origin as Figs.~4 and 5 of the main text. Before redistribution the coercive jump starts at the white dot in B7. The circle has radius 8~nm. Hatching marks the already reversed grain B3.
(b) Shift of coercivity for redistribution within this radius. Positive steps $s$ follow the gradient at fixed total increment. The magnitude of $s$ is the largest absolute change in $K_1$ among cells. Circles (B7) and squares (B0) identify the grain carrying the largest share of the squared mode amplitude. The line gives the initial linear prediction.
(c) Full range of $s$, with (b) boxed. The same ten grains reverse at coercivity throughout.}
\end{figure}

\paragraph*{Redistribution in the $\Hc$ design of sample~B}
In the design of sample~B optimized for $\Hc$, grains B3 and B4 reverse first and the coercive jump of the other ten grains starts in B7 [Fig.~\ref{fig:kinks}(a)].
We redistribute anisotropy among the grain cells within 8~nm of this site at fixed total increment. Positive steps follow the gradient of $\Hc$. To probe the local response we allow individual cells to exceed the design bounds.

Initially $\Hc$ rises as the gradient predicts, but only up to a gain of about 0.30~mT [Fig.~\ref{fig:kinks}(b)]. The gain then levels off as the largest share of the squared mode amplitude shifts from B7 to B0.
Steps in the opposite direction lower $\Hc$ nearly linearly over the entire range tested [Fig.~\ref{fig:kinks}(c)]. B3 and B4 still reverse before the other ten grains reverse together, so the change of site leaves the reversal sequence intact.

\FloatBarrier
\section*{Supplemental Note 5. Dependence on cell size}

\begin{figure}[htbp]
\centering
\includegraphics[width=\linewidth]{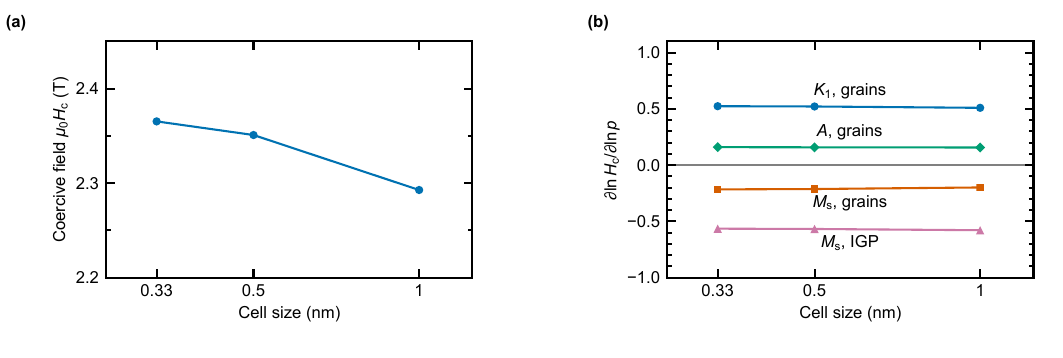}
\caption{Cell-size dependence of the coercive field and its derivatives in sample~B.
(a) Coercive field for successive subdivisions of the same grain and boundary geometry.
(b) Logarithmic derivatives of $\Hc$ with respect to the anisotropy constant $K_1$ (circles), exchange stiffness $A$ (diamonds), and saturation magnetization $\Ms$ (squares) of the grains and $\Ms$ of the intergranular phase excluding triple junctions (IGP, triangles). Each parameter is varied uniformly within the indicated phase.
The gray line marks zero.}
\label{fig:cellsize}
\end{figure}

\paragraph*{Polycrystals}
We refine the grid by dividing every cell into smaller cells with the same material parameters, which preserves the geometry of the grains and boundary layers.
Using the $1/3$-nm grid as the reference, the coercive field of sample~B differs by 3.1\% on the 1-nm grid. The sensitivities to $K_1$, $\Ms$, and exchange stiffness in the grains differ by at most 2\% on the 0.5-nm grid and 8\% on the 1-nm grid (Fig.~\ref{fig:cellsize}).
The negative derivative of $\mu_0\Hc$ with respect to $\ln K_1$ in grain B2 (Sec.~IV~A of the main text) is $-8.79$, $-8.23$, and $-8.12$~mT for cell sizes of $1$, $1/2$, and $1/3$~nm, respectively.

For the designs of sample~B we subdivide each cell from 1 to 0.5~nm without reoptimizing. The coercive field of the unmodified magnet rises from 2.293 to 2.351~T.
The gains in coercivity over the unmodified magnet on the same grid are 0.16~T for the 2-nm shell (0.23~T with 1-nm cells), 0.51~T for the design optimized for $\Hone$ (0.55~T), 0.61~T for $\Hv$ (0.70~T), and 0.81~T for $\Hc$ (0.93~T).

In sample~A the same eleven grains reverse at coercivity on the 1-nm and 0.5-nm grids and the critical mode remains concentrated in A6. The derivatives of $\mu_0\Hc$ with respect to $\ln K_1$ in A6, A2, and A8 are $+863$, $-45.2$, and $-7.24$~mT on the 0.5-nm grid and $+857$, $-34.6$, and $-7.10$~mT on the 1-nm grid.
The 96-grain samples use 2-nm cells (Appendix~A). In sample~C, refining to 1-nm cells changes the instability that sets coercivity, and the largest share of the mode shifts from grain C64 to C10.

\paragraph*{Domain-wall depinning}
In the depinning problem of Appendix~C a domain wall is pinned at the interface between phases I and II, and phase I differs from phase II in one or more of $A$, $K_1$, and $\Ms$. When all three are reduced, the depinning field and its derivatives with respect to the six material parameters converge to the continuum expressions at second order with decreasing cell size.
The largest discretization errors occur when the exchange stiffness and magnetization change across the interface while the anisotropy remains uniform.
At 1~nm the deviations reach 3.2\% for the field and 19\% for the derivatives.
At 0.5~nm all six derivatives lie within 2.3\% of the continuum values.

\FloatBarrier
\section*{Supplemental Note 6. Designs across microstructures}

\paragraph*{Seven 12-grain magnets}
Table~\ref{tab:seeds} lists the three reversal fields of the unmodified magnet, the four reference designs, and the optimized designs in the seven 12-grain samples of Sec.~V~C of the main text.
Samples B, D, E, and F reverse in one jump before modification, and in samples G, A, and H one grain reverses first.
All modified magnets have a mean anisotropy increment of $0.05K_1$ in the grain interiors and a local upper bound of $0.5K_1$.

\begin{table}[htbp]
\centering\footnotesize
\caption{\label{tab:seeds}Reversal fields (T) for seven 12-grain magnets with different microstructures.
The rows give the field of the first jump $\mu_0\Hone$, the field $\mu_0\Hv$ at which more than 5\% of the grain-interior volume has reversed, and the coercive field $\mu_0\Hc$.
Parentheses give the number of grains reversing at the first jump.
The four reference designs are defined in Table~I of the main text.
``As for $\Hc$'' indicates the same anisotropy increment in every cell as in the design optimized for coercivity. Each such entry applies to all three rows.}
\resizebox{\linewidth}{!}{%
\begin{tabular}{llcccccccc}
\toprule
 & & & & \multicolumn{2}{c}{Shell} & & \multicolumn{3}{c}{Optimized for} \\
\cmidrule(lr){5-6}\cmidrule(lr){8-10}
Sample & Field & No increment & Uniform & 2~nm & 1~nm & Initial ranking & $H_\mathrm{c}$ & $\Hv$ & $H_{\mathrm{sw},1}$ \\
\midrule
B & $\mu_0H_{\mathrm{sw},1}$ & 2.293 (12) & 2.350 (1) & 2.449 (1) & 2.547 (12) & 2.605 (12) & 2.330 (1) & 2.324 (1) & 2.841 (12) \\
 & $\mu_0\Hv$ & 2.293 & 2.354 & 2.466 & 2.547 & 2.605 & 2.347 & 2.991 & 2.841 \\
 & $\mu_0\Hc$ & 2.293 & 2.392 & 2.522 & 2.547 & 2.605 & 3.222 & 2.991 & 2.841 \\
\midrule
D & $\mu_0H_{\mathrm{sw},1}$ & 2.693 (12) & 2.781 (12) & 2.904 (12) & 2.968 (12) & 2.784 (12) & 3.436 (12) &  &  \\
 & $\mu_0\Hv$ & 2.693 & 2.781 & 2.904 & 2.968 & 2.784 & 3.436 & as for $H_\mathrm{c}$ & as for $H_\mathrm{c}$ \\
 & $\mu_0\Hc$ & 2.693 & 2.781 & 2.904 & 2.968 & 2.784 & 3.436 &  &  \\
\addlinespace
E & $\mu_0H_{\mathrm{sw},1}$ & 2.407 (12) & 2.458 (12) & 2.552 (12) & 2.592 (1) & 2.503 (12) & 3.096 (12) &  &  \\
 & $\mu_0\Hv$ & 2.407 & 2.458 & 2.552 & 2.610 & 2.503 & 3.096 & as for $H_\mathrm{c}$ & as for $H_\mathrm{c}$ \\
 & $\mu_0\Hc$ & 2.407 & 2.458 & 2.552 & 2.610 & 2.503 & 3.096 &  &  \\
\addlinespace
F & $\mu_0H_{\mathrm{sw},1}$ & 2.396 (12) & 2.456 (12) & 2.558 (12) & 2.656 (12) & 2.632 (12) & 2.951 (12) &  &  \\
 & $\mu_0\Hv$ & 2.396 & 2.456 & 2.558 & 2.656 & 2.632 & 2.951 & as for $H_\mathrm{c}$ & as for $H_\mathrm{c}$ \\
 & $\mu_0\Hc$ & 2.396 & 2.456 & 2.558 & 2.656 & 2.632 & 2.951 &  &  \\
\midrule
G & $\mu_0H_{\mathrm{sw},1}$ & 2.232 (1) & 2.276 (1) & 2.349 (1) & 2.421 (1) & 2.309 (1) & 2.304 (1) &  & 2.636 (3) \\
 & $\mu_0\Hv$ & 2.486 & 2.599 & 2.772 & 2.831 & 2.805 & 3.470 & as for $H_\mathrm{c}$ & 2.636 \\
 & $\mu_0\Hc$ & 2.486 & 2.599 & 2.772 & 2.831 & 2.805 & 3.470 &  & 2.759 \\
\addlinespace
A & $\mu_0H_{\mathrm{sw},1}$ & 2.331 (1) & 2.390 (1) & 2.490 (1) & 2.573 (1) & 2.431 (1) & 2.427 (1) &  & 2.882 (12) \\
 & $\mu_0\Hv$ & 2.512 & 2.578 & 2.678 & 2.773 & 2.536 & 3.087 & as for $H_\mathrm{c}$ & 2.882 \\
 & $\mu_0\Hc$ & 2.512 & 2.578 & 2.678 & 2.773 & 2.536 & 3.087 &  & 2.882 \\
\addlinespace
H & $\mu_0H_{\mathrm{sw},1}$ & 2.317 (1) & 2.371 (1) & 2.457 (1) & 2.499 (1) & 2.327 (1) & 2.343 (1) &  & 2.894 (12) \\
 & $\mu_0\Hv$ & 2.674 & 2.764 & 2.908 & 2.982 & 2.855 & 3.489 & as for $H_\mathrm{c}$ & 2.894 \\
 & $\mu_0\Hc$ & 2.674 & 2.764 & 2.908 & 2.982 & 2.855 & 3.489 &  & 2.894 \\
\bottomrule
\end{tabular}%
}
\end{table}

\paragraph*{Relaxation with precession}
The fields in Table~\ref{tab:seeds} follow from energy minimization at each field. To test the effect of relaxation on subsequent jumps, we follow the demagnetization curves of these magnets again in steps of 0.02~T.
Whenever a grain reverses or $M_z/M_\mathrm{sat}$ changes by more than 0.02, we repeat the step by integrating the Landau--Lifshitz--Gilbert equation at the new field, starting from the preceding equilibrium.
We use either damping alone or precession with a damping constant $\alpha$ of 1 or 0.1.

With damping alone every event ends in the state reached by the minimizer, with the same coercive field.
With precession the coercive fields shift relative to energy minimization at the same step size, by at most 0.2~mT in sample~B and by up to $-66.5$~mT for a resolved fold, in the $\Hc$ design of sample~A at $\alpha=1$.
At $\alpha=0.1$ an early jump reverses the entire sample in three reference designs, for which we take the midpoint of the 20-mT field step as the coercive field.
With precession and 20-mT steps, the $\Hc$ design gains 0.335--0.701~T over the 2-nm shell and 0.242--0.617~T over the best of the four reference designs in Table~\ref{tab:seeds} across the 14 pairs of sample and damping constant.

\paragraph*{Two 96-grain magnets with weaker intergranular coupling}
For the weakly coupled samples~C and~L we use the algorithm in Appendix~D to optimize the field of the first jump, the 5\% field and the coercive field with the same budget and stopping rule.
Because the problem is not concave, we compared the runs for each sample, and a run adopted the best design of the others if that design raised the field optimized by the run by more than 0.1~mT.
In both samples, as in sample~B, more than 5\% of the grain-interior volume has reversed before the coercive jump in the design optimized for $\Hc$ but not in the design optimized for $\Hv$.

\FloatBarrier
\section*{Supplemental Note 7. Magnetic textures}

\paragraph*{Collapse of a magnetic bubble}
The collapse of a magnetic bubble provides a test of Eq.~(7) of the main text for a texture whose stability limit is a fold.
The bubble in the platelet of Appendix~A is stabilized by the magnetostatic field without Dzyaloshinskii--Moriya interaction.
A bubble with a Bloch wall, magnetized against a field along the normal, shrinks as the field is raised and collapses at $\mu_0H_\mathrm{col}=37.00$~mT, where its radius is 56~nm.
The algorithm of Appendix~B locates this event as a fold without modification.
The gradient from Eq.~(7) of the main text gives the logarithmic derivatives $-2.31$, $-2.05$ and 9.72 with respect to $K_1$, $A$ and $\Ms$.
They satisfy the sum rule of Eq.~\eqref{eq:sumrule} to $10^{-10}$, and those with respect to $K_1$ and $\Ms$ agree with central finite differences of the recomputed collapse field to within $4\times10^{-7}$.

\paragraph*{Elliptic instability of a skyrmion}
Extrapolating the instability field $\Hel$ of Sec.~VI of the main text to vanishing cell size gives $0.564\,H_D$ with $\mu_0H_D=D^2/(2A\Ms)$ (Appendix~A), close to the field $0.56\,H_D$ at which the elliptic mode (quadrupolar magnon) softens in an infinite film~\cite{schutte2014}.

\begin{figure}[htbp]
\centering
\includegraphics[width=\linewidth]{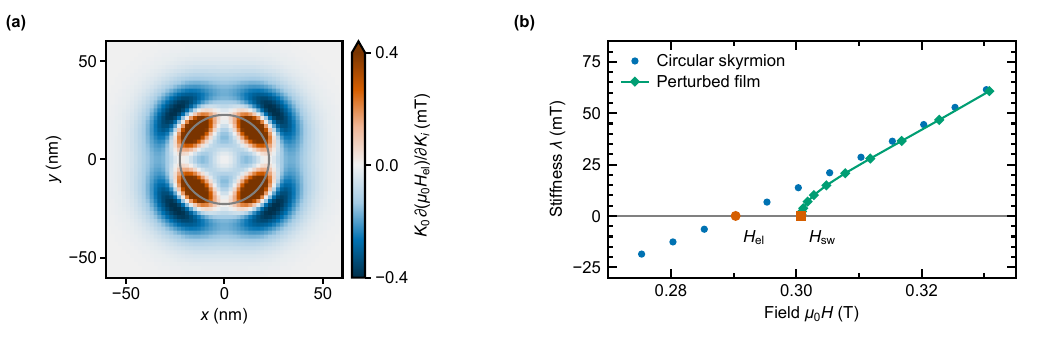}
\caption{\label{fig:skdetail}Effect of perpendicular and in-plane anisotropy on the elliptic instability of a skyrmion.
(a) Sensitivity $K_0\,\partial(\mu_0\Hel)/\partial K_i$ to symmetry-preserving changes in perpendicular anisotropy, with $K_0=D^2/(4A)$. The gray contour marks $m_z=0$. The color scale is limited to $\pm0.4$~mT.
(b) Stiffness of the elliptic mode in the unperturbed film (blue circles). For an in-plane anisotropy of $3$~kJ~m$^{-3}$ favoring one diagonal, green diamonds give the lowest stiffness among modes even under a $180^\circ$ rotation. The orange circle and square mark the instability of the circular skyrmion at $\Hel$ and the fold at $\Hsw$, respectively.}
\end{figure}

A perpendicular anisotropy lowers $H_\mathrm{el}$ outside the wall and, more weakly, in the core, and raises it on the wall along the diagonals [Fig.~\ref{fig:skdetail}(a)].
On the grid the elliptic mode has two orientations, along the diagonals and along the axes, with critical fields 1.5~mT apart, and the stability limit is the larger of the two fields.
For the allocation in Sec.~VI of the main text we fill symmetry-related groups of cells in order of the most negative derivative for the diagonal mode, up to 10\% of $K_0=D^2/(4A)$ per cell and a mean of 0.2\% of $K_0$.
The orientation along the axes then lies 0.34~mT above the diagonal one and sets the limit, so that an increment placed by the gradient of one orientation is limited by the other.

An in-plane anisotropy $K$ that favors one diagonal of the film couples linearly to the elliptic mode (Sec.~VI of the main text). The metastable branch then ends at a fold at a field $\Hsw$ above $\Hel$ [Fig.~\ref{fig:skdetail}(b)]. Movie~3 shows the elongation that follows for $K=3$~kJ~m$^{-3}$.

\FloatBarrier
\section*{Supplemental Movies}

In all movies the states at successive fields of a curve are equilibria.
At a given field, successive minimization iterates show the spatial progression of reversal. The frame interval has no physical time scale.

\paragraph*{Movie 1. Reversal of the largest sample}
Magnetization $m_z$ in the three planes through the site where the coercive jump starts (black circle) in the 1820-grain magnet of Fig.~\ref{fig:large} ($1.7\times10^{7}$ cells). The field step is 0.05~T.
Thin lines outline the boundary layers.
The periodic box is drawn with the site at its center.
The bottom panel shows the demagnetization curve of the relaxed states and the coercive field (triangle).

\paragraph*{Movie 2. Demagnetization of the designs}
Magnetization $m_z$ in the section at $y=17.5$~nm of Fig.~5(b) of the main text for the uniform shell and the designs optimized for $\Hc$ and $H_{\mathrm{sw},1}$.
The field step is 0.02~T. When a sweep ends, its map and curve marker stay at the last recorded field, indicated above that map.
Black lines outline the boundary layers, and the curves are drawn below.
In the design optimized for $\Hc$, two of the 12 grains have reversed by 2.36~T and the others reverse only at 3.222~T.
The design optimized for $H_{\mathrm{sw},1}$ reverses in a single jump at 2.841~T.

\paragraph*{Movie 3. Elliptic instability of a skyrmion}
Magnetization $m_z$ of the film of Fig.~6 of the main text with the symmetry-breaking perturbation of Fig.~\ref{fig:skdetail}(b) ($K=3$~kJ~m$^{-3}$).
We lower the field and record the relaxed skyrmion down to 1~mT above the instability at $\mu_0\Hsw=0.3008$~T.
At 1~mT below this field, successive minimization steps show the skyrmion extending into a stripe along a diagonal of the grid.
The right panel shows the mean magnetization against the field.

\bibliography{refs}